\documentclass[11pt]{article}
\usepackage{amsmath,amssymb,amsfonts,mathrsfs}
\usepackage[margin=1in]{geometry}
\usepackage[hidelinks]{hyperref}
\hypersetup{
pdftitle={Second-Order Response of a Renormalized Point Interaction under Spectral Gaussian Metric Fluctuations},
pdfsubject={Deterministic and spectral Gaussian metric response on compact Riemannian surfaces}
}

\title{Second-Order Response of a Renormalized Point Interaction\\
under Spectral Gaussian Metric Fluctuations}
\author{$^1$Mutlu Can Kartal, $^2$O. Teoman Turgut\\$^{1,2 }$Department of Physics, Bogazici University, Bebek, 34342, İstanbul, Turkey\\$^1$mutlucankartal98@hotmail.com, $^2$turgutte@boun.edu.tr}
\date{}

\newcommand{\B}{\mathsf B}
\newcommand{\dd}{\,d}
\newcommand{\norm}[1]{\lVert#1\rVert}

\newcommand{\Tr}{\operatorname{tr}}
\newcommand{\Ric}{\operatorname{Ric}}
\newcommand{\vol}{\operatorname{Vol}}

\begin{document}
\maketitle

\begin{abstract}
We study the response of a renormalized point interaction to a small
perturbation of the metric on a compact Riemannian surface. In general a  fixed
smooth real potential can be added to the Laplacian. We obtain
the first two terms of a perturbative expansion of an isolated bound-state energy and
construct the corresponding normalized Green-column responses (normalized wavefunctions),
including the moving-energy and normalization terms. The
expectation values are then computed with respect to a centered random
Gaussian symmetric-tensor field whose covariance is an inverse power
of the tensor rough Laplacian, with independent trace and traceless
weights. This gives spectral formulas for the second-order mean
energy shift, the leading energy variance, the mean normalized
wavefunction, and the averaged probability density. The
natural-measure observables retain mixed correlations with the volume
density. Probability normalization is verified directly at the level
of the response tensors. On a rectangular flat two-torus the covariance and
the energy, wavefunction, and density responses take the form of explicit
Fourier lattice sums. 
There are many technical Appendices, various calculations, and conditions under which the method works are relegated to these sections, to make the reading a bit easier.   

\end{abstract}

\section{Introduction}
\label{sec:introduction}

A point interaction provides a simple quantum system in which to ask how
the geometry of space enters a bound-state energy and wavefunction.
Although the interaction is singular, its effect on the resolvent can
be described explicitly \cite{albeverio2005}. In two dimensions the
diagonal free Green function diverges, and the Hamiltonian must be
defined by renormalization or by a self-adjoint extension. On a
Riemannian manifold, heat-kernel renormalization expresses the spectral
problem in terms of a principal operator \cite{erman2010,dogan2012}.
For a single interaction this operator reduces to a scalar function:
subtraction at a reference energy gives a finite diagonal resolvent
difference, and the zeros of the principal function determine the new
bound-state energies. The relation between the free and interacting
spectra and eigenfunctions is discussed in \cite{akbas2023}, and the
completeness relation for renormalized systems in \cite{erman2025}.

Here we vary the metric while keeping the interaction point and the
renormalization parameters fixed. On a fixed smooth compact Riemannian
surface without boundary we write $g_\varepsilon=g+\varepsilon h$ and take
$H_0[g]=-\Delta_g+U$, with $U$ a fixed smooth real multiplication
potential. A change of metric alters the differential operator and
also the measure that defines its Hilbert space. To compare normalized
states at different metrics we therefore first identify these spaces
unitarily. Multiplication by the square root of the volume-density
ratio transports the Hamiltonian to the fixed space $L^2(M,d\mu_g)$.
It introduces local terms in the operator and a factor at each
endpoint of its kernels. On returning to the natural diagonal in
the principal function, these factors give $\rho_\varepsilon(a)^{-1}$.

Our deterministic calculation uses operator perturbation theory
\cite{kato1995}, heat-kernel methods \cite{davies1989}, and the
spectral geometry of compact manifolds \cite{chavel1984,urakawa2017}.
Section~\ref{sec:metric} gives the operator expansion through
second order; Sections~\ref{sec:energy-response} and
\ref{sec:wavefunction} apply it to the energy and the normalized state.

The dependence of Laplacian spectral data on the metric has been
studied previously by some authors. For closed connected surfaces,
Uhlenbeck's analysis of metric variations gives generic simplicity
of the Laplace spectrum \cite{uhlenbeck1976}. For ergodic
Schr\"odinger operators on covering manifolds, Lenz, Peyerimhoff, and
Veseli\'c obtained a self-averaging integrated density of states when
both the metric and the potential are random \cite{lenz2004}.
Dello Schiavo, Kopfer, and Sturm studied how a conformal change of
metric driven by a fractional Gaussian field affects the heat kernel
and spectral gap \cite{delloschiavo2024}. Our work is similar  to their approach in spirit however, our question concerns the
response of a particular bound state to a tensor perturbation of the
metric, with the renormalized interaction held fixed.

There is also a possible connection with inverse spectral geometry. Non-isometric
manifolds can have the same Laplace eigenvalues, but the local Weyl
counting function also records eigenfunction weights. Wang, Wyman,
and Xi show that, on a compact connected manifold with simple Laplace
spectrum, knowledge of this function at every point determines the
metric \cite{wangwymanxi2026}. In our problem the
reference-subtracted Green function samples the weights
$|\phi_n(a)|^2$ at one prescribed interaction point. It is this
dependence on local spectral data that the two studies share a common ground; nevertheless,
we do not seek to recover the metric from the point interaction in this work.

To specify the random perturbation, we use the rough Laplacian on
symmetric covariant tensors and its parallel decomposition into trace
and traceless parts. Spectral constructions of scalar Gaussian fields
are available on manifolds \cite{borovitskiy2020}; intrinsic Gaussian
vector fields require kernels with values in the appropriate bundles
\cite{robertnicoud2024}. Gaussian measures on spaces of metrics and
related models of random geometry have also been studied previously
\cite{clarke2015,delloschiavo2024}. These works motivate a covariance
defined intrinsically, without identifying distinct tangent spaces.
The spectral weights determine when this covariance is nonnegative.
Continuity of the response to a change of metric is a separate
property of the quantum system.

For a selected simple bound state, the energy coefficients follow
from the change of the zero of the renormalized principal function.
The normalized wavefunction requires more information: one must
evaluate the free Green column for the perturbed metric at the
moving energy and normalize it. The resulting tensor responses can be contracted
directly with the covariance, without first averaging the individual
Hamiltonian or heat-kernel terms. Centering makes the linear means
vanish. Nevertheless, the squared linear energy response determines
the leading energy variance, and the mean square of the linear
wavefunction response contributes to the mean probability density.

The covariance defined here is a positive semidefinite trace-class
operator, degenerate at $\alpha=-1$, with Sobolev-regular samples. Under such an assumption, the most convenient approach is to truncate the covariance operator to a finite dimensional spectral subspaces and then take the limit. To pass from finitely many Gaussian modes
to the coefficient expectations of the full field, we use explicit
continuity bounds for the renormalized deterministic responses.
Appendix~\ref{app:response-continuity} proves the two natural
diagonal heat-variation bounds and all four estimates in
\eqref{eq:deterministic-continuity}. In particular, the Green
column and the normalized state have continuous responses in $L^2$
and locally uniformly away from the interaction point. Together with the Sobolev summability of the Gaussian field,
these estimates justify the infinite-dimensional contractions
of the deterministic response coefficients. Our interest here
is in the statistical properties of these coefficients through
second order in the metric perturbation.

The rectangular flat torus permits an explicit evaluation of these
responses. In its parallel orthonormal frame the metric perturbation
has one constant trace polarization and two constant traceless ones.
They share a scalar Fourier covariance kernel, while their weights
remain distinct. The same Fourier basis diagonalizes the free
Hamiltonian when $U=0$, so a metric mode transfers a definite
lattice momentum between two resolvent factors. This allows us to
follow the displacement of the bound-state energy and the change
of its normalized Green column through the Gaussian average.

Section \ref{sec:setting} fixes the point-interaction convention.
Sections \ref{sec:metric} and \ref{sec:energy-response} give the
deterministic operator, principal-function, and energy responses.
The covariance and energy statistics are developed in
Sections \ref{sec:covariance}--\ref{sec:energy-statistics}.
Sections \ref{sec:wavefunction} and \ref{sec:wave-statistics}
construct and average the normalized state. Section
\ref{sec:torus-application} evaluates these responses on a rectangular
flat two-torus. Section \ref{sec:conditions} gives consistency checks and analytic
conditions. The appendices provide the explicit heat-response
kernels and some of the algebra needed to verify the principal formulas.

\section{Geometric and operator-theoretic setting}
\label{sec:setting}

Let $(M,g)$ be a smooth compact two-dimensional Riemannian manifold
without boundary. We use $\Delta_g=\operatorname{div}_g\nabla$ and
\begin{equation}
H_0[g]=-\Delta_g+U,\qquad
U\in C^\infty(M,\mathbb R),\qquad
\mathcal H_g=L^2(M,d\mu_g).
\label{eq:H0}
\end{equation}
The inner product is conjugate-linear in the first variable.
The free operator is self-adjoint on $H^2(M)$, bounded below,
and has compact resolvent. No nonnegativity of $H_0$ is assumed.
Write $R_0(E)=(H_0-E)^{-1}$ and denote its kernel relative to
$d\mu_g$ by $G_0(E;x,y)$. If
$H_0\phi_n=E_{g,n}\phi_n$, then
\begin{align}
G_0(E;x,y)&=\sum_n
 \frac{\phi_n(x)\overline{\phi_n(y)}}{E_{g,n}-E},\notag\\
G_0(E;x,y)&=\int_0^\infty e^{tE}K_0(t;x,y)\,dt,
 \qquad E<\inf\operatorname{spec}H_0,\quad x\ne y,
\label{eq:free-kernel}
\end{align}
with the usual kernel or distributional interpretation. The heat
kernel here includes $U$.

Fix $a\in M$, a real renormalization parameter $1/\alpha_R$, and a
reference energy $E_R=-\mu_R^2<\inf\operatorname{spec}H_0$.
The renormalized principal function is
\begin{equation}
\Phi_g(E)=\frac1{\alpha_R}
 +\int_0^\infty(e^{tE_R}-e^{tE})K_0(t;a,a)\,dt .
\label{eq:principal}
\end{equation}
The subtraction is made before the lower heat-time cutoff is
removed. The two-dimensional asymptotic formula
\[
K_0(t;a,a)=(4\pi t)^{-1}(1+O(t)),\qquad t\downarrow0,
\]
makes the subtracted integrand $O(1)$ near zero. The separate unrenormalized
diagonal Green functions are not finite quantities. A single
subtraction also has a locally integrable leading term in dimension
three, but all calculations here are on a surface.

Appendix \ref{app:principal-subtraction} derives (\ref{eq:principal})
with a common cutoff and gives its convergent spectral representation.

The interacting resolvent is specified by the Krein formula
\begin{equation}
R_\delta(E)=R_0(E)
 +\frac{|G_0(E;\cdot,a)\rangle
         \langle G_0(E;\cdot,a)|}{\Phi_g(E)}
\label{eq:Krein}
\end{equation}
for real $E$ away from the free and interacting spectra, with
analytic continuation understood when needed. This is a
resolvent definition of the point interaction, rather than an
ordinary bounded rank-one potential on $L^2$; see
\cite{erman2010,dogan2012,akbas2023}. All later heat integrals
are restricted to energies below the free spectrum.

Choose a zero $E_0$ satisfying
\begin{equation}
\Phi_0(E_0)=0,\qquad
E_0<\inf\operatorname{spec}H_0,\qquad
D=\Phi_0'(E_0)\ne0,\qquad \Phi_0=\Phi_g.
\label{eq:chosen-zero}
\end{equation}
The resolvent has a simple pole there. Its range is spanned by
the free Green column, and
\begin{align}
-\Phi_g'(E)
 &=\int_0^\infty t e^{tE}K_0(t;a,a)\,dt
   =\|G_0(E;\cdot,a)\|_g^2,\notag\\
\psi_0&=\frac{G_0(E_0;\cdot,a)}{\sqrt{-D}}.
\label{eq:base-norm}
\end{align}
In particular $D<0$ for this branch. The semigroup proof of the
norm identity is given in Appendix \ref{app:normalization}.
The singularity of the Green column at $a$ is compatible with
$L^2$ in dimension two. Pointwise wavefunction formulas below
are stated for observation points $X\ne a$.

\section{Metric perturbation and the transported Hamiltonian}
\label{sec:metric}

Let $h$ initially be a smooth real symmetric covariant two-tensor,
and let $g_\varepsilon=g+\varepsilon h$ remain positive definite
for sufficiently small $\varepsilon$. All tensor indices on $h$
are raised and lowered with the background metric:
\begin{equation}
h^{ij}=g^{ik}g^{jl}h_{kl},\qquad
h^i{}_j=g^{ik}h_{kj},\qquad
q=g^{ij}h_{ij},\qquad r=h_{ij}h^{ij}.
\label{eq:traces}
\end{equation}
There is no factorial in any second-order coefficient. The inverse
metric and density ratio satisfy
\begin{align}
g_\varepsilon^{ij}
 &=g^{ij}-\varepsilon h^{ij}
       +\varepsilon^2h^i{}_kh^{kj}+O(\varepsilon^3),\notag\\
\rho_\varepsilon:=\frac{d\mu_{g_\varepsilon}}{d\mu_g}
 &=1+\frac{\varepsilon}2q
       +\varepsilon^2\left(\frac{q^2}8-\frac r4\right)
       +O(\varepsilon^3).
\label{eq:metric-density}
\end{align}
The positive multiplication map
\begin{equation}
J_\varepsilon=\rho_\varepsilon^{1/2}:
L^2(M,d\mu_{g_\varepsilon})\longrightarrow\mathcal H_g
\label{eq:unitary}
\end{equation}
is unitary, since $d\mu_{g_\varepsilon}=\rho_\varepsilon d\mu_g$.
Its expansions are
\begin{align}
J_\varepsilon
 &=1+\frac{\varepsilon}4q+
   \varepsilon^2\left(\frac{q^2}{32}-\frac r8\right)
      +O(\varepsilon^3),\notag\\
J_\varepsilon^{-1}
 &=1-\frac{\varepsilon}4q+
   \varepsilon^2\left(\frac{q^2}{32}+\frac r8\right)
      +O(\varepsilon^3).
\label{eq:J-expansion}
\end{align}

Set $\widetilde H_\varepsilon
=J_\varepsilon H_0[g_\varepsilon]J_\varepsilon^{-1}$.
With $s_\varepsilon=\frac12\log\rho_\varepsilon$, direct
differentiation gives the exact identity
\begin{align}
\widetilde H_\varepsilon f
={}&-\nabla_i(g_\varepsilon^{ij}\nabla_j f)+U f
 +\left[\nabla_i(g_\varepsilon^{ij}\nabla_js_\varepsilon)
       +g_\varepsilon^{ij}\nabla_is_\varepsilon
                              \nabla_js_\varepsilon\right]f .
\label{eq:exact-transport}
\end{align}
The cancellation of its first-derivative terms is shown in
Appendix \ref{app:geometry}. Because $U$ is fixed multiplication,
it commutes with $J_\varepsilon$ and has no separate perturbation.
Expanding (\ref{eq:exact-transport}) yields
\begin{equation}
\widetilde H_\varepsilon
=H_0+\varepsilon V^{(1)}
      +\varepsilon^2V^{(2)}+O(\varepsilon^3),
\label{eq:H-expansion}
\end{equation}
where
\begin{align}
V^{(1)}[h]f
 &=\nabla_i(h^{ij}\nabla_j f)+\frac14(\Delta_gq)f,
\label{eq:V1}\\
V^{(2)}[h,h]f
 &=-\nabla_i(h^i{}_kh^{kj}\nabla_j f)\notag\\
 &\quad+\left[-\frac18\Delta_gr
     -\frac14\nabla_i(h^{ij}\nabla_jq)
     +\frac1{16}|\nabla q|_g^2\right]f .
\label{eq:V2}
\end{align}
These coefficients initially act on smooth functions. Resolvent
and heat expansions are interpreted on their appropriate Sobolev
domains, or after testing and regularization as specified below;
the differential operators are not treated as bounded operators
on $L^2$.

The transported free resolvent has the expansion
\begin{align}
\widetilde R_\varepsilon(E)
={}&R_0(E)-\varepsilon R_0V^{(1)}R_0\notag\\
 &+\varepsilon^2\left(R_0V^{(1)}R_0V^{(1)}R_0
                     -R_0V^{(2)}R_0\right)+O(\varepsilon^3).
\label{eq:R-expansion}
\end{align}
The operator order is retained throughout. For
$T_\varepsilon(t)=e^{-t\widetilde H_\varepsilon}$,
the first two heat coefficients are
\begin{align}
T_1(t)&=-\int_0^t T_0(t-s)V^{(1)}T_0(s)\,ds,\notag\\
T_2(t)&=\int_0^t ds_1\int_0^{s_1}ds_2\,
 T_0(t-s_1)V^{(1)}T_0(s_1-s_2)V^{(1)}T_0(s_2)\notag\\
&\quad-\int_0^tT_0(t-s)V^{(2)}T_0(s)\,ds .
\label{eq:Duhamel}
\end{align}
The ordered region $0<s_2<s_1<t$ already accounts for the two
insertions; no factor $1/2$ is present.

Let $G_\varepsilon^{\mathrm{nat}}$ and
$K_{g_\varepsilon}^{\mathrm{nat}}$ be free kernels integrated
against $d\mu_{g_\varepsilon}$, and put tildes on kernels integrated
against $d\mu_g$. Writing out the conjugated integral operators gives
\begin{align}
\widetilde G_\varepsilon(E;x,y)
 &=\rho_\varepsilon(x)^{1/2}
   G_\varepsilon^{\mathrm{nat}}(E;x,y)
   \rho_\varepsilon(y)^{1/2},\notag\\
K_{g_\varepsilon}^{\mathrm{nat}}(t;a,a)
 &=\rho_\varepsilon(a)^{-1}\widetilde K_\varepsilon(t;a,a).
\label{eq:kernel-transport}
\end{align}
The source factor in the first identity follows from the measure in
the second integration slot. The analogous diagonal Green relation
is only used with a heat cutoff or after reference subtraction.

\section{Principal-function and bound-state energy responses}
\label{sec:energy-response}

\subsection{Heat responses and the renormalized principal function}

The transported diagonal coefficients of (\ref{eq:Duhamel}) are
\begin{align}
K_1[h](t;a,a)
 &=\int_M h^{ij}(x)\mathcal A_{ij}(t;x,a)d\mu_g(x),\notag\\
K_2[h,h](t;a,a)
 &=\int_{M^2}h^{ij}(x)
 [\mathcal B^{(11)}_{ij,kl}+\mathcal B^{(2)}_{ij,kl}](t;x,y;a)
 h^{kl}(y)d\mu_g(x)d\mu_g(y).
\label{eq:heat-pairings}
\end{align}
Here $\mathcal B^{(11)}$ is the ordered two-insertion response;
$\mathcal B^{(2)}$ represents the single $V^{(2)}$ insertion.
Their explicit expressions and tested distributional interpretation
are in Appendix \ref{app:heat}. In particular,
$\mathcal B^{(2)}$ contains a covariant delta distribution and its
first and second derivatives. These derivatives act on the test
tensors; they do not vanish as coefficients.

The inverse density is
\begin{equation}
\rho_\varepsilon(a)^{-1}
=1-\frac{\varepsilon}2q(a)
 +\varepsilon^2\left(\frac{q(a)^2}8+\frac{r(a)}4\right)
 +O(\varepsilon^3).
\label{eq:rho-inverse}
\end{equation}
Thus the natural diagonal heat coefficients are
\begin{align}
\kappa_0(t)&=K_0(t;a,a),\notag\\
\kappa_1[h](t)&=K_1[h](t;a,a)-\frac12q(a)K_0(t;a,a),\notag\\
\kappa_2[h,h](t)&=K_2[h,h](t;a,a)-\frac12q(a)K_1[h](t;a,a)
 +\left(\frac{q(a)^2}8+\frac{r(a)}4\right)K_0(t;a,a).
\label{eq:kappa}
\end{align}
With $w_E(t)=e^{tE_R}-e^{tE}$, the principal function expands as
\begin{align}
\Phi_{g_\varepsilon}(E)
 &=\Phi_0(E)+\varepsilon\Phi_1[h](E)
             +\varepsilon^2\Phi_2[h,h](E)+O(\varepsilon^3),\notag\\
\Phi_j[h,\ldots,h](E)
 &=\int_0^\infty w_E(t)\kappa_j[h,\ldots,h](t)\,dt,
 \qquad j=1,2.
\label{eq:Phi-expansion}
\end{align}
The renormalization parameters are fixed during metric variation.
All coincident heat-time integrals in this paper mean the complete
reference-subtracted combination, paired with the tensor fields
before cutoff removal. Splitting that combination into individually
ultraviolet-sensitive terms does not assert their separate convergence.

\subsection{The moving zero}

Let
\begin{equation}
E_\varepsilon=E_0+\varepsilon E_1[h]
                      +\varepsilon^2E_2[h,h]+O(\varepsilon^3).
\label{eq:E-series}
\end{equation}
Expanding each term of (\ref{eq:Phi-expansion}) at $E_0$ gives
\begin{align}
\Phi_0(E_\varepsilon)
 &=\Phi_0(E_0)+\varepsilon DE_1
    +\varepsilon^2\left(DE_2+\frac12\Phi_0''(E_0)E_1^2\right)
    +O(\varepsilon^3),\notag\\
\varepsilon\Phi_1[h](E_\varepsilon)
 &=\varepsilon\Phi_1[h](E_0)
    +\varepsilon^2E_1\Phi_1'[h](E_0)+O(\varepsilon^3),\notag\\
\varepsilon^2\Phi_2[h,h](E_\varepsilon)
 &=\varepsilon^2\Phi_2[h,h](E_0)+O(\varepsilon^3).
\label{eq:Phi-Taylor}
\end{align}
The coefficient equations in
$\Phi_{g_\varepsilon}(E_\varepsilon)=0$ are therefore
\begin{align}
DE_1+\Phi_1[h](E_0)&=0,\notag\\
DE_2+\Phi_2[h,h](E_0)+E_1\Phi_1'[h](E_0)
                 +\frac12\Phi_0''(E_0)E_1^2&=0.
\label{eq:E-coefficient}
\end{align}
Solving successively gives
\begin{align}
E_1[h]&=-\frac{\Phi_1[h](E_0)}D,\label{eq:E1}\\
E_2[h,h]&=-\frac{\Phi_2[h,h](E_0)}D
 +\frac{\Phi_1[h](E_0)\Phi_1'[h](E_0)}{D^2}
 -\frac{\Phi_0''(E_0)\Phi_1[h](E_0)^2}{2D^3}.
\label{eq:E2}
\end{align}
In particular $E_2=\tfrac12E_\varepsilon''(0)$. Primes
differentiate energy while $h,E_R,\alpha_R$ remain fixed.

The responses can be written as tensor pairings
\begin{align}
E_1[h]&=\int_M h^{ij}(x)\mathcal E_{ij}(x;a)d\mu_g(x),\notag\\
E_2[h,h]&=\int_{M^2}h^{ij}(x)\mathcal E_{ij,kl}(x,y;a)
                        h^{kl}(y)d\mu_g(x)d\mu_g(y).
\label{eq:E-pairings}
\end{align}
The linear kernel is
\begin{equation}
\mathcal E_{ij}(x;a)=-\frac1D\int_0^\infty w_{E_0}(t)
 \left[\mathcal A_{ij}(t;x,a)
 -\frac12g_{ij}(x)\delta_a^g(x)K_0(t;a,a)\right]dt .
\label{eq:E-linear-kernel}
\end{equation}
The complete quadratic kernel is displayed in
Appendix \ref{app:energy-kernel}. It contains the two heat
responses, the source-density contacts, the symmetric product
of the linear response and its frozen-$D$ energy derivative,
and the $\Phi_0''$ product. Equation (\ref{eq:E2}) is therefore
encoded once in $\mathcal E_{ij,kl}$, rather than supplemented
by separate stochastic corrections later.

\section{Gaussian metric fluctuations and spectral covariance}
\label{sec:covariance}

We now make $h$ a centered real Gaussian symmetric tensor field.
Let $\mathscr L=\nabla^*\nabla$ be the nonnegative rough Laplacian
on $L^2(M,S^2T^*M)$ with fibre inner product
$u_{ij}v^{ij}$. Its orthogonal trace projections are
\begin{equation}
P_{\mathrm{tr}}u=\frac12(\operatorname{tr}_gu)g,\qquad
P_{\mathrm{tf}}u=u-P_{\mathrm{tr}}u.
\label{eq:projections}
\end{equation}
We use exactly the covariance
\begin{equation}
\mathscr C=\sigma^2(\mathscr L+\mu_{\mathrm{cov}}^2)^{-p}
       [2P_{\mathrm{tf}}+2(1+\alpha)P_{\mathrm{tr}}],
\qquad
\sigma>0,\quad\mu_{\mathrm{cov}}>0,\quad
\alpha\geq-1,\quad p>8.
\label{eq:C}
\end{equation}
The optional normalization is fixed to $\mathcal N=1$.
Consequently $\sigma^2$ is an amplitude that controls the scale of variance, not necessarily the
diagonal variance. The parameters $\alpha,\mu_{\mathrm{cov}}$
are unrelated to $\alpha_R,\mu_R$.
If $M$ is connected, one may write
$\mu_{\mathrm{cov}}=\gamma/\operatorname{diam}_g(M)$, where
$\gamma>0$ is an arbitrary constant.

The metric compatibility makes both projections parallel. They
commute with $\mathscr L$ and its spectral functions. Choose a
real orthonormal eigen basis adapted to these sectors:
\begin{equation}
\mathscr Le_A=\kappa_Ae_A,\qquad
c_A=\sigma^2a_A(\kappa_A+\mu_{\mathrm{cov}}^2)^{-p},
\quad
a_A=\begin{cases}
2,&P_{\mathrm{tf}}e_A=e_A,\\
2(1+\alpha),&P_{\mathrm{tr}}e_A=e_A.
\end{cases}
\label{eq:cA}
\end{equation}
Then $\mathscr Ce_A=c_Ae_A$ and
\begin{equation}
\langle u,\mathscr Cu\rangle
=\sum_Ac_A|\langle e_A,u\rangle|^2\geq0 .
\label{eq:C-positive}
\end{equation}
In this orthonormal basis $\mathscr C$ is self-adjoint. Its
eigenvalue on a traceless mode is
$2\sigma^2(\kappa_A+\mu_{\mathrm{cov}}^2)^{-p}$; on a pure trace
mode it is $2(1+\alpha)\sigma^2(\kappa_A+\mu_{\mathrm{cov}}^2)^{-p}$.
The factor multiplying $1+\alpha$ is strictly positive. Testing
(\ref{eq:C-positive}) on any unit trace mode therefore requires
$1+\alpha\geq0$, and this condition also suffices in both sectors.
At $\alpha=-1$ the covariance is positive semidefinite but
degenerate: it annihilates the entire trace sector.

Weyl's law for elliptic operators \cite{hormander1968}, in its
Laplace-type bundle form \cite[Theorem~3.3.1]{baer2018}, gives
$\#\{A:\kappa_A\leq\Lambda\}\sim
3\,\operatorname{Area}_g(M)\Lambda/(4\pi)$ as $\Lambda\to\infty$.
The rank three of $S^2T^*M$ multiplies the leading coefficient,
without changing the exponent. Thus $\sum_Ac_A<\infty$ for $p>1$,
as required for a Gaussian covariance on $L^2(M,S^2T^*M)$.

On a probability space $(\Omega,\mathcal F,\mathbb P)$ take
independent real random variables $\xi_A:\Omega\to\mathbb R$,
each with law $\mathcal N(0,1)$, so that
$\mathbb E[\xi_A]=0$ and $\mathbb E[\xi_A\xi_B]=\delta_{AB}$.
The amplitude of the orthonormal tensor mode $e_A$ is then
$\sqrt{c_A}\,\xi_A$. Since the expected squared $L^2(M,S^2T^*M)$
norm of a tail of the series is the sum of its $c_A$, the series
converges in mean square in that space. This is the
Karhunen--Lo\`eve representation of a centered Gaussian field with
covariance $\mathscr C$ \cite{bogachev1998,janson1997}. Its series
and covariance bitensor are
\begin{align}
h&=\sum_A\sqrt{c_A}\,\xi_Ae_A,\notag\\
C_{ij,k'l'}(x,y)
 &:=\mathbb E[h_{ij}(x)h_{k'l'}(y)]
   =\sum_Ac_A(e_A)_{ij}(x)(e_A)_{k'l'}(y).
\label{eq:KL}
\end{align}
Primed indices belong to $y$. In response pairings both index
pairs are raised using their own background metric. In particular,
\begin{equation}
C^{ij,k'l'}(x,y)
=g^{ir}(x)g^{js}(x)g^{k'u'}(y)g^{l'v'}(y)C_{rs,u'v'}(x,y).
\label{eq:C-raised}
\end{equation}
There is no unspecified off-diagonal tensor identification.

For later use, let $-\Delta_g\varphi_n=\lambda_n\varphi_n$
be a real scalar orthonormal system and let $t_b$ be real
orthonormal traceless tensor eigenmodes,
$\mathscr Lt_b=\nu_bt_b$. The Schr\"odinger modes $\phi_n$ in
(\ref{eq:free-kernel}) solve $(-\Delta_g+U)\phi_n=E_{g,n}\phi_n$
and enter the Green function and the point-interaction response.
The scalar modes $\varphi_n$ instead determine the trace part of the
covariance. The two eigensystems need not coincide for nonconstant
$U$; when $U=0$ the same eigenbasis may be used for both.
The Levi-Civita connection makes $g$ parallel, so
\[
\nabla^*\nabla(\varphi_n g)=(-\Delta_g\varphi_n)g
 =\lambda_n\varphi_n g,\qquad
\left\|\frac{\varphi_n g}{\sqrt2}\right\|_{L^2(S^2T^*M)}^2
 =\frac12\int_M|\varphi_n|^2g_{ij}g^{ij}\,d\mu_g=1.
\]
Here $g_{ij}g^{ij}=2$ on a surface. The tensors $\varphi_n g/\sqrt2$
thus form a normalized pure-trace eigenbasis. Consequently
\begin{align}
C_p(x,y)&=\sum_n
 \frac{\varphi_n(x)\varphi_n(y)}
      {(\lambda_n+\mu_{\mathrm{cov}}^2)^p},\notag\\
C_{ij,k'l'}(x,y)
 &=\sigma^2(1+\alpha)g_{ij}(x)g_{k'l'}(y)C_p(x,y)\notag\\
 &\quad+2\sigma^2\sum_b
 \frac{(t_b)_{ij}(x)(t_b)_{k'l'}(y)}
      {(\nu_b+\mu_{\mathrm{cov}}^2)^p}.
\label{eq:C-sectors}
\end{align}
For scalar fields, spectral functions of the Laplacian give
Mat\'ern covariances on compact manifolds \cite{borovitskiy2020};
spherical harmonic covariance expansions are studied in
\cite{langschwab2015}. For vector fields, a related construction uses
the Hodge Laplacian \cite{robertnicoud2024}. In (\ref{eq:C-sectors})
the bundle is instead $S^2T^*M$: the two weights follow from our
choice (\ref{eq:C}) and the normalization of its tensor modes.
This tensor-spectral formula is retained on curved surfaces.
Only in a global parallel frame on a flat torus does it factor as
\begin{equation}
C_{ij,kl}(x,y)=\sigma^2C_p(x,y)
       (g_{ik}g_{jl}+g_{il}g_{jk}+\alpha g_{ij}g_{kl}).
\label{eq:C-flat}
\end{equation}
Appendix \ref{app:flat-covariance} derives (\ref{eq:C-flat}) from the
two fibre projectors.
The actual general coincidence kernel need not have this isotropic
form.

The spectral Sobolev norm is
$\|u\|_{H^s}^2=\sum_A(1+\kappa_A)^s|\langle e_A,u\rangle|^2$.
For the truncation $h_N$ of (\ref{eq:KL}) to the first $N$ modes,
orthonormality gives
$\|h_N\|_{H^s}^2=\sum_{A\leq N}(1+\kappa_A)^s c_A\xi_A^2$.
Taking expectations, using $\mathbb E[\xi_A^2]=1$, and passing to the
nonnegative series gives
\begin{equation}
\mathbb E\|h\|_{H^s}^2
 =\sum_Ac_A(1+\kappa_A)^s<\infty,\qquad s<p-1 .
\label{eq:Gaussian-Sobolev}
\end{equation}
Indeed, the Weyl count bounds the contribution from
$2^j\leq 1+\kappa_A<2^{j+1}$ by a constant times
$2^{j(1+s-p)}$, a summable series when $p-s>1$. Finite expected
squared norm gives convergence of the mode series both in mean square
and almost surely in $H^s$: the squared tail is the tail of an almost
surely finite nonnegative series. Thus $p>7$ suffices for $H^6$.
We keep the stronger hypothesis $p>8$ in (\ref{eq:C}), which also gives
$H^7$ almost surely. On a compact surface $H^6\hookrightarrow C^{4,\eta}$
for every $0<\eta<1$. This supplies differentiable samples for the
geometric variations, without asserting $C^\infty$ regularity for finite
$p$. All finite moments of the $H^6$ norm exist \cite{bogachev1998}.

Wick's moment identities hold for every finite Gaussian sum,
independently of $p$. By \eqref{eq:Gaussian-Sobolev}, the covariance decay
gives convergence of the Gaussian series in $L^2(\Omega;H^6)$.
Appendix~\ref{app:response-continuity} proves continuity of the
deterministic responses in the $H^6$ topology. Together these
facts justify the infinite-dimensional Taylor-coefficient
contractions in Section~\ref{sec:conditions}.2.

For a continuous linear response $L$ and continuous symmetric
bilinear response $B$ on this space, finite spectral truncation
and $\mathbb E[\xi_A\xi_B]=\delta_{AB}$ give
\begin{align}
\mathbb E[L[h]]&=0,\notag\\
\mathbb E[L[h]L'[h]]&=\sum_Ac_AL[e_A]L'[e_A],\notag\\
\mathbb E[B[h,h]]&=\sum_Ac_AB[e_A,e_A].
\label{eq:Gaussian-contractions}
\end{align}
The summability argument and the distributional interpretation
are supplied in Section \ref{sec:conditions}. All centered odd
Gaussian moments vanish, by symmetry of the characteristic
functional. No fourth-order contraction is needed to obtain
the second-order means or the leading variance.

\section{Ensemble-averaged energy and energy variance}
\label{sec:energy-statistics}

Define the degree-two deterministic Taylor polynomial
$E_\varepsilon^{[2]}=E_0+\varepsilon E_1[h]
+\varepsilon^2E_2[h,h]$.
More generally, $X_\varepsilon^{[2]}$ denotes the degree-two Taylor
polynomial of a deterministic response at $\varepsilon=0$, evaluated
on the Gaussian field $h$. After products, norm squares or variances
of such polynomials are formed, we retain only the terms
of degrees zero, one and two in $\varepsilon$.
Applying (\ref{eq:Gaussian-contractions}) to the existing tensor
responses gives
\begin{align}
\mathbb E[E_1]&=0,\notag\\
\mathbb E[E_2]
 &=\int_{M^2}\mathcal E_{ij,kl}(x,y;a)C^{ij,kl}(x,y)
             d\mu_g(x)d\mu_g(y)\notag\\
 &=\sum_Ac_AE_2[e_A,e_A],\notag\\
\mathbb E[E_\varepsilon^{[2]}]
 &=E_0+\varepsilon^2\sum_Ac_AE_2[e_A,e_A].
\label{eq:mean-energy}
\end{align}
Each integral is a distributional pairing, not an assertion
that $\mathcal E_{ij,kl}$ is smooth. The explicit sector
decomposition is
\begin{align}
\mathbb E[E_2]
={}&2\sigma^2\sum_b
 \frac{E_2[t_b,t_b]}{(\nu_b+\mu_{\mathrm{cov}}^2)^p}\notag\\
&+2(1+\alpha)\sigma^2\sum_n
 \frac{E_2[\varphi_ng/\sqrt2,\varphi_ng/\sqrt2]}
      {(\lambda_n+\mu_{\mathrm{cov}}^2)^p}.
\label{eq:mean-energy-sectors}
\end{align}
In particular, every summand retains all three terms of
(\ref{eq:E2}). Equivalently the mean coefficient is
\begin{align}
\mathbb E[E_2]
={}&-\frac1D\sum_Ac_A\Phi_2[e_A,e_A](E_0)
 +\frac1{D^2}\sum_Ac_A\Phi_1[e_A](E_0)\Phi_1'[e_A](E_0)\notag\\
&-\frac{\Phi_0''(E_0)}{2D^3}
                  \sum_Ac_A\Phi_1[e_A](E_0)^2 .
\label{eq:mean-energy-origins}
\end{align}
Source-density terms are already included in $\Phi_2$ and
$\mathcal E_{ij,kl}$ and are not added again. There is no general
sign assertion for this mean shift.

For the variance, center the polynomial before squaring:
\begin{align}
\operatorname{Var}(E_\varepsilon^{[2]})
={}&\varepsilon^2\mathbb E[E_1^2]
 +2\varepsilon^3\mathbb E[E_1(E_2-\mathbb E E_2)]\notag\\
 &+\varepsilon^4\operatorname{Var}(E_2).
\label{eq:variance-polynomial}
\end{align}
The cubic term is zero because $E_1E_2$ is odd in the centered
Gaussian field. The leading coefficient is
\begin{align}
V_E:=\mathbb E[E_1^2]
 &=\int_{M^2}\mathcal E_{ij}(x;a)C^{ij,kl}(x,y)
             \mathcal E_{kl}(y;a)d\mu_g(x)d\mu_g(y)\notag\\
 &=\sum_Ac_AE_1[e_A]^2\geq0\notag\\
 &=2\sigma^2\sum_b
 \frac{E_1[t_b]^2}{(\nu_b+\mu_{\mathrm{cov}}^2)^p}
 +2(1+\alpha)\sigma^2\sum_n
 \frac{E_1[\varphi_ng/\sqrt2]^2}
      {(\lambda_n+\mu_{\mathrm{cov}}^2)^p}.
\label{eq:energy-variance}
\end{align}
This nonnegativity follows from the covariance, even when
$\alpha<0$ in its admissible range. On a flat torus its integral
form contains both $2\mathcal E_{ij}(x)\mathcal E^{ij}(y)$
and $\alpha\,\operatorname{tr}\mathcal E(x)
\operatorname{tr}\mathcal E(y)$ multiplied by $\sigma^2C_p(x,y)$.
The trace term cannot be discarded.

Equations (\ref{eq:mean-energy})--(\ref{eq:energy-variance})
give the mean energy and the leading contribution to the
energy variance at the level of the perturbative coefficients.
The convergence of the corresponding infinite-dimensional
Gaussian contractions is established in
Section~\ref{sec:conditions}.2.

\section{The normalized bound-state wavefunction}
\label{sec:wavefunction}

\subsection{Off-diagonal free Green responses}

The pole state requires the free Green column at the corrected
energy. Its metric expansion at fixed $E$ is
\begin{equation}
\widetilde G_\varepsilon(E;X,a)
 =G_0(E;X,a)+\varepsilon G_1[h](E;X,a)
   +\varepsilon^2G_2[h,h](E;X,a)+O(\varepsilon^3).
\label{eq:G-series}
\end{equation}
The first two responses are the kernels of
$-R_0V^{(1)}R_0$ and
$R_0V^{(1)}R_0V^{(1)}R_0-R_0V^{(2)}R_0$.
They are free resolvent responses, not the full interacting
resolvent evaluated at its pole.

For smooth scalar $L,R$, integration of the divergences
\begin{align}
\nabla_i(Lh^{ij}\nabla_jR),\qquad
\nabla_i(LR\nabla^iq-q\nabla^i(LR))
\label{eq:Green-divergences}
\end{align}
gives
\begin{equation}
-\int_M LV^{(1)}R\,d\mu_g
=\int_Mh^{ij}\left[
 \nabla_{(i}L\nabla_{j)}R-\frac14g_{ij}\Delta_g(LR)\right]d\mu_g.
\label{eq:Green-IBP}
\end{equation}
Parentheses denote symmetrization with weight $1/2$.
Taking $L(y)=G_0(E;X,y)$ and $R(y)=G_0(E;y,a)$ gives
\begin{align}
\mathcal G^{(1)}_{ij}(E;X,a;y)
={}&\nabla_{y,(i}G_0(E;X,y)\nabla_{y,j)}G_0(E;y,a)\notag\\
&-\frac14g_{ij}(y)\Delta_y
          [G_0(E;X,y)G_0(E;y,a)],\notag\\
G_1[h](E;X,a)
={}&\int_Mh^{ij}(y)\mathcal G^{(1)}_{ij}(E;X,a;y)d\mu_g(y).
\label{eq:G1-kernel}
\end{align}
For $X\ne a$ the endpoint singularities are distinct.
Distributional differentiation in this formula includes
endpoint-supported terms.

The second response can be written
\begin{equation}
G_2[h,h](E;X,a)
=\int_{M^2}h^{ij}(y)\mathcal G^{(2)}_{ij,kl}(E;X,a;y,z)
                    h^{kl}(z)d\mu_g(y)d\mu_g(z).
\label{eq:G2-pair}
\end{equation}
A complete definition in terms of smooth positive-time heat
kernels, the ordered two-insertion coefficient, and the local
delta terms is given in Appendix \ref{app:heat}. It avoids
unqualified products of singular Green kernels. Thus the
off-diagonal information is independently specified; it is not
inferred solely from diagonal energy-response tensors.

\subsection{Evaluation at the moving energy}

Expanding both the metric and energy arguments in
(\ref{eq:G-series}) yields
\begin{align}
F_0(X)&=G_0(E_0;X,a),\notag\\
F_1[h](X)&=G_1[h](E_0;X,a)+E_1[h]G_0'(E_0;X,a),\notag\\
F_2[h,h](X)&=G_2[h,h](E_0;X,a)+E_1[h]G_1'[h](E_0;X,a)\notag\\
&\quad+E_2[h,h]G_0'(E_0;X,a)
          +\frac12E_1[h]^2G_0''(E_0;X,a).
\label{eq:F}
\end{align}
For example,
$\varepsilon G_1[h](E_\varepsilon)
=\varepsilon G_1[h](E_0)
+\varepsilon^2E_1G_1'[h](E_0)+O(\varepsilon^3)$.
The last two terms of $F_2$ come from the ordinary Taylor
series of $G_0(E_\varepsilon)$, while the displayed mixed
term comes from varying the energy inside the first metric
response.

There are explicit moving-energy response distributions
$\mathcal T,\mathcal U$ such that
\begin{align}
F_1[h](X)&=\int_Mh^{ij}(y)\mathcal T_{ij}(X;y)d\mu_g(y),\notag\\
F_2[h,h](X)&=\int_{M^2}h^{ij}(y)\mathcal U_{ij,kl}(X;y,z)
                     h^{kl}(z)d\mu_g(y)d\mu_g(z).
\label{eq:F-pair}
\end{align}
Use representatives symmetric under exchange of the two tensor
slots in quadratic pairings. Suppressing only the fixed energy
$E_0$ and endpoints on the right, their definitions are
\begin{align}
\mathcal T_{ij}(X;y)
={}&\mathcal G^{(1)}_{ij}(E_0;X,a;y)
       +\mathcal E_{ij}(y;a)G_0'(E_0;X,a),\notag\\
\mathcal U_{ij,kl}(X;y,z)
={}&\mathcal G^{(2)}_{ij,kl}(E_0;X,a;y,z)\notag\\
&+\frac12\left[
 \mathcal E_{ij}(y;a)\partial_E\mathcal G^{(1)}_{kl}(E_0;X,a;z)
 +\partial_E\mathcal G^{(1)}_{ij}(E_0;X,a;y)\mathcal E_{kl}(z;a)
 \right]\notag\\
&+\mathcal E_{ij,kl}(y,z;a)G_0'(E_0;X,a)\notag\\
&+\frac12\mathcal E_{ij}(y;a)\mathcal E_{kl}(z;a)
                                     G_0''(E_0;X,a).
\label{eq:TU}
\end{align}
The exchanged products yield $E_1G_1'$ without an additional
factor, whereas the final term retains the Taylor factor $1/2$.

\subsection{Normalization and cancellation of the source density}

Transport of the natural Green column gives
\begin{equation}
U_\varepsilon:=
J_\varepsilon G_\varepsilon^{\mathrm{nat}}(E_\varepsilon;\cdot,a)
=\rho_\varepsilon(a)^{-1/2}
       \widetilde G_\varepsilon(E_\varepsilon;\cdot,a).
\label{eq:source-column}
\end{equation}
Write
\begin{align}
Q_\varepsilon&=\|\widetilde G_\varepsilon
                      (E_\varepsilon;\cdot,a)\|_g^2
          =Q_0+\varepsilon Q_1+\varepsilon^2Q_2+O(\varepsilon^3),
\notag\\
Q_0&=\|F_0\|_g^2=-D,\notag\\
Q_1&=2\operatorname{Re}\langle F_0,F_1\rangle_g,\notag\\
Q_2&=\|F_1\|_g^2+
             2\operatorname{Re}\langle F_0,F_2\rangle_g .
\label{eq:Q}
\end{align}
The square of the source factor must also enter the norm:
\begin{equation}
S_\varepsilon:=\|U_\varepsilon\|_g^2
=\rho_\varepsilon(a)^{-1}Q_\varepsilon
=-\Phi_{g_\varepsilon}'(E_\varepsilon).
\label{eq:source-norm}
\end{equation}
The last equality follows from the natural semigroup identity
and unitarity; Appendix \ref{app:normalization} gives the details.
Since $\rho_\varepsilon(a)^{-1/2}>0$, its cancellation occurs
after taking the norm:
\begin{equation}
\widetilde\psi_\varepsilon
=\frac{U_\varepsilon}{\sqrt{S_\varepsilon}}
=\frac{\widetilde G_\varepsilon(E_\varepsilon;\cdot,a)}
                                      {\sqrt{Q_\varepsilon}} .
\label{eq:normalized-column}
\end{equation}
The positive normalization and continuous real Green-column phase
are fixed throughout the perturbation.

Multiplying the column by the inverse square root of
(\ref{eq:Q}) gives
\begin{align}
\widetilde\psi_\varepsilon
 &=\psi_0+\varepsilon\psi_1[h]
                  +\varepsilon^2\psi_2[h,h]+O(\varepsilon^3),\notag\\
\psi_1[h]
 &=\frac1{\sqrt{Q_0}}\left(F_1-\frac{Q_1}{2Q_0}F_0\right),\notag\\
\psi_2[h,h]
 &=\frac1{\sqrt{Q_0}}\left[
 F_2-\frac{Q_1}{2Q_0}F_1
 +\left(\frac{3Q_1^2}{8Q_0^2}-\frac{Q_2}{2Q_0}\right)F_0
 \right].
\label{eq:psi-coefficients}
\end{align}
Equations (\ref{eq:F}) and (\ref{eq:Q}) specify every term,
including the moving energy, the $\|F_1\|^2$ part of $Q_2$,
and the square of $Q_1$. These are normalized state responses,
not bare Green-column corrections.

\subsection{Linear and quadratic normalized response tensors}

To display their tensor kernels, define
\begin{align}
b_{ij}(y)&=\operatorname{Re}
                 \langle F_0,\mathcal T_{ij}(\cdot;y)\rangle_g,\notag\\
H_{ij,kl}(y,z)&=\operatorname{Re}
                 \langle\mathcal T_{ij}(\cdot;y),
                        \mathcal T_{kl}(\cdot;z)\rangle_g,\notag\\
u_{ij,kl}(y,z)&=\operatorname{Re}
                 \langle F_0,\mathcal U_{ij,kl}(\cdot;y,z)\rangle_g,
\notag\\
d_{ij,kl}(y,z)&=H_{ij,kl}(y,z)+2u_{ij,kl}(y,z).
\label{eq:bHdu}
\end{align}
These are defined by first testing the tensor slots with smooth
fields and then taking the inner products. This avoids any claim
that arbitrary singular kernel distributions can be multiplied
pointwise. They represent
$Q_1[h]=2\int h^{ij}b_{ij}$ and
$Q_2[h,h]=\iint h^{ij}d_{ij,kl}h^{kl}$.
Consequently
\begin{align}
\mathcal W_{ij}(X;y)
 &=\frac1{\sqrt{Q_0}}\left[
       \mathcal T_{ij}(X;y)-\frac{b_{ij}(y)}{Q_0}F_0(X)\right],
\label{eq:W}\\
\mathcal Z_{ij,kl}(X;y,z)
 &=\frac1{\sqrt{Q_0}}\bigg[
 \mathcal U_{ij,kl}(X;y,z)\notag\\
 &\qquad-\frac{b_{ij}(y)\mathcal T_{kl}(X;z)
                     +\mathcal T_{ij}(X;y)b_{kl}(z)}{2Q_0}\notag\\
 &\qquad+\left(\frac{3b_{ij}(y)b_{kl}(z)}{2Q_0^2}
                     -\frac{d_{ij,kl}(y,z)}{2Q_0}\right)F_0(X)
 \bigg].
\label{eq:Z}
\end{align}
Their pairings are
\begin{align}
\psi_1[h](X)&=\int_Mh^{ij}(y)\mathcal W_{ij}(X;y)d\mu_g(y),\notag\\
\psi_2[h,h](X)&=\int_{M^2}h^{ij}(y)\mathcal Z_{ij,kl}(X;y,z)
                         h^{kl}(z)d\mu_g(y)d\mu_g(z).
\label{eq:psi-pair}
\end{align}
The term involving $d$ contains the complete norm-square
contribution from $F_1$, including its energy shift. No separate
normalization is introduced in the stochastic step.

\section{Ensemble-averaged wavefunction and probability density}
\label{sec:wave-statistics}

The same Gaussian contraction used for the energy applies to
(\ref{eq:psi-pair}). Thus
\begin{align}
\mathbb E[\psi_1[h](X)]&=0,\notag\\
\mathbb E[\psi_2[h,h](X)]
 &=\int_{M^2}\mathcal Z_{ij,kl}(X;y,z)C^{ij,kl}(y,z)
                      d\mu_g(y)d\mu_g(z)\notag\\
 &=\sum_Ac_A\psi_2[e_A,e_A](X)\notag\\
 &=2\sigma^2\sum_b
  \frac{\psi_2[t_b,t_b](X)}{(\nu_b+\mu_{\mathrm{cov}}^2)^p}\notag\\
 &\quad+2(1+\alpha)\sigma^2\sum_n
  \frac{\psi_2[\varphi_ng/\sqrt2,\varphi_ng/\sqrt2](X)}
       {(\lambda_n+\mu_{\mathrm{cov}}^2)^p}.
\label{eq:mean-psi2}
\end{align}
In particular the mean of the Taylor polynomial is
\begin{equation}
\mathbb E[\widetilde\psi_\varepsilon^{[2]}(X)]
 =\psi_0(X)+\varepsilon^2
                    \sum_Ac_A\psi_2[e_A,e_A](X).
\label{eq:mean-psi}
\end{equation}
The phase convention in (\ref{eq:normalized-column}) is necessary
to define this mean amplitude. It is generally not a normalized
state.

The probability density requires a different contraction. Before
averaging, its quadratic coefficient is
\begin{align}
|\widetilde\psi_\varepsilon(X)|^2
={}&|\psi_0(X)|^2+
 2\varepsilon\operatorname{Re}
       [\overline{\psi_0(X)}\psi_1[h](X)]\notag\\
&+\varepsilon^2\left[
 |\psi_1[h](X)|^2+
 2\operatorname{Re}
       [\overline{\psi_0(X)}\psi_2[h,h](X)]\right]+\cdots .
\label{eq:density-expansion}
\end{align}
The first quadratic term gives
\begin{align}
V_\psi(X):=\mathbb E|\psi_1[h](X)|^2
 &=\int_{M^2}\overline{\mathcal W_{ij}(X;y)}
  C^{ij,kl}(y,z)\mathcal W_{kl}(X;z)d\mu_g(y)d\mu_g(z)\notag\\
 &=\sum_Ac_A|\psi_1[e_A](X)|^2\notag\\
 &=2\sigma^2\sum_b
 \frac{|\psi_1[t_b](X)|^2}{(\nu_b+\mu_{\mathrm{cov}}^2)^p}\notag\\
 &\quad+2(1+\alpha)\sigma^2\sum_n
 \frac{|\psi_1[\varphi_ng/\sqrt2](X)|^2}
      {(\lambda_n+\mu_{\mathrm{cov}}^2)^p}\geq0 .
\label{eq:Vpsi}
\end{align}
Combining the two terms, the averaged density through degree two is
\begin{align}
\mathbb E\bigl|\widetilde\psi_\varepsilon^{[2]}(X)\bigr|^2
={}&|\psi_0(X)|^2+\varepsilon^2\left[
 V_\psi(X)+2\operatorname{Re}\left(
 \overline{\psi_0(X)}\sum_Ac_A\psi_2[e_A,e_A](X)\right)\right].
\label{eq:mean-density}
\end{align}
Squaring the polynomial state can generate powers
$\varepsilon^3$ and $\varepsilon^4$, which we
discard. The difference from the squared mean amplitude
has leading coefficient $V_\psi(X)$.
A probability density is nonnegative, but its second-order
truncation need not be nonnegative at every point.

\subsection{Natural-measure observables}

The natural state is
$\psi_\varepsilon^{\mathrm{nat}}
=\rho_\varepsilon^{-1/2}\widetilde\psi_\varepsilon$.
At the observation point $X$ this gives
\begin{align}
\psi_\varepsilon^{\mathrm{nat}}(X)
={}&\psi_0(X)+\varepsilon\left[\psi_1[h](X)
                         -\frac14q(X)\psi_0(X)\right]\notag\\
&+\varepsilon^2\left[
 \psi_2[h,h](X)-\frac14q(X)\psi_1[h](X)
 +\left(\frac{q(X)^2}{32}+\frac{r(X)}8\right)\psi_0(X)\right]
 +\cdots .
\label{eq:natural-expansion}
\end{align}
The actual spectral coincidence quantities are
\begin{align}
v_q(X):=\mathbb E[q(X)^2]
 &=\sum_Ac_A[\operatorname{tr}_ge_A(X)]^2
   =4(1+\alpha)\sigma^2C_p(X,X),\notag\\
v_r(X):=\mathbb E[r(X)]
 &=2(1+\alpha)\sigma^2C_p(X,X)
   +2\sigma^2\sum_b
       \frac{|t_b(X)|_g^2}{(\nu_b+\mu_{\mathrm{cov}}^2)^p}.
\label{eq:vqvr}
\end{align}
These formulas follow by contraction of (\ref{eq:C-sectors}).
The mixed term is
\begin{align}
M_q(X):=\mathbb E[q(X)\psi_1[h](X)]
 &=\int_Mg_{ij}(X)C^{ij,kl}(X,y)
                       \mathcal W_{kl}(X;y)d\mu_g(y)\notag\\
 &=\sum_Ac_A\operatorname{tr}_ge_A(X)\,\psi_1[e_A](X)\notag\\
 &=2(1+\alpha)\sigma^2\int_MC_p(X,y)g^{kl}(y)
                              \mathcal W_{kl}(X;y)d\mu_g(y).
\label{eq:Mq}
\end{align}
It cannot be replaced by a product of means. Averaging
(\ref{eq:natural-expansion}) gives
\begin{align}
\mathbb E\bigl[(\psi_\varepsilon^{\mathrm{nat}})^{[2]}(X)\bigr]
={}&\psi_0(X)+\varepsilon^2\left[
 \sum_Ac_A\psi_2[e_A,e_A](X)-\frac14M_q(X)\right.\notag\\
&\left.\hspace{25mm}
 +\left(\frac{v_q(X)}{32}+\frac{v_r(X)}8\right)\psi_0(X)\right].
\label{eq:mean-natural-psi}
\end{align}
Similarly, using
$|\psi_\varepsilon^{\mathrm{nat}}|^2
=\rho_\varepsilon^{-1}|\widetilde\psi_\varepsilon|^2$,
\begin{align}
\mathbb E\bigl|(\psi_\varepsilon^{\mathrm{nat}})^{[2]}(X)\bigr|^2
={}&|\psi_0(X)|^2+\varepsilon^2\bigg[
 V_\psi(X)+2\operatorname{Re}
    \big(\overline{\psi_0(X)}\mathbb E[\psi_2(X)]\big)\notag\\
&-\operatorname{Re}\big(\overline{\psi_0(X)}M_q(X)\big)
 +\left(\frac{v_q(X)}8+\frac{v_r(X)}4\right)|\psi_0(X)|^2
 \bigg],
\label{eq:mean-natural-density}
\end{align}
up to the second order. The natural scalar density is relative to a random measure.
Pathwise,
\begin{equation}
|\psi_\varepsilon^{\mathrm{nat}}|^2d\mu_{g_\varepsilon}
=|\widetilde\psi_\varepsilon|^2d\mu_g .
\label{eq:physical-measure}
\end{equation}
Thus (\ref{eq:mean-density}) describes the averaged physical
probability measure relative to the fixed background volume.
The average natural scalar density must not be multiplied by
a separately averaged volume form.

\section{Application to Gaussian Metric Fluctuations on a Flat Two-Torus}
\label{sec:torus-application}

\subsection{Fourier data and the metric covariance}

Let $T^2=\mathbb R^2/(L_1\mathbb Z\times L_2\mathbb Z)$, with
$g_{ij}=\delta_{ij}$, area $\mathcal V=L_1L_2$, and $U=0$. We take
$g_\varepsilon=I+\varepsilon h$, keep the interaction at $a$, and
write $z=X-a$. For the unperturbed torus the
spectral equation of a point interaction and its Green-function
eigenstates have a Fourier description
\cite[Secs.~3--4]{rudnickueberschaer2012}; see also the survey
\cite{ueberschaer2014}. Here we keep the point interaction fixed and vary
the metric. The advantage of this background is that translations
preserve an orthonormal frame: derivatives of the tensor components
are ordinary derivatives in the same frame in which the free
Hamiltonian is diagonal.

For $n\in\mathbb Z^2$ set
\[
 k_n=(2\pi n_1/L_1,\,2\pi n_2/L_2),\qquad
 \phi_n(X)=\mathcal V^{-1/2}e^{ik_n\cdot X},\qquad
 \lambda_n=|k_n|^2 .
\]
These are orthonormal particle modes; $\partial_j\phi_n=ik_{n,j}\phi_n$
gives $H_0\phi_n=-\Delta\phi_n=\lambda_n\phi_n$. All lattice sums
include zero, for both particle momenta and metric transfers. With
$d_n(E)=\lambda_n-E$ and $r_n(E)=1/d_n(E)$, $E<0$, the free and
reference-subtracted kernels give
\begin{gather}
 G_0(E;X,Y)=\frac1{\mathcal V}\sum_n r_n(E)e^{ik_n\cdot(X-Y)},
 \label{eq:torus-free}\\
 \boxed{\displaystyle
 \Phi_0(E)=\frac1{\alpha_R}+\frac1{\mathcal V}
             \sum_n\big[r_n(E_R)-r_n(E)\big].}
 \label{eq:torus-principal}
\end{gather}
The column in (\ref{eq:torus-free}) is in $L^2$; off its pole one
may use heat (Abel) summation. Its separate diagonal sum diverges
logarithmically. In the principal function the difference equals
$(E_R-E)r_n(E_R)r_n(E)=O(|n|^{-4})$, hence is absolutely summable.
Fix the negative zero $\Phi_0(E_0)=0$ and put $r_n=r_n(E_0)$ for
bound-state quantities. Differentiation and Parseval's identity give
\begin{equation}
 \begin{aligned}
 D=\Phi_0'(E_0)&=-\mathcal V^{-1}\sum_n r_n^2=-Q_0,\qquad
 \Phi_0''(E_0)=-2\mathcal V^{-1}\sum_n r_n^3,\\
 F_0(z)&=\mathcal V^{-1}\sum_n r_ne^{ik_n\cdot z},\qquad
 \psi_0(z)=F_0(z)/\sqrt{Q_0}.
 \end{aligned}
 \label{eq:torus-background}
\end{equation}

In the parallel frame the constant fibre polarizations of
(\ref{eq:fibre-basis}) are
\[
 B^0=\frac1{\sqrt2}\begin{pmatrix}1&0\\0&1\end{pmatrix},\qquad
 B^1=\frac1{\sqrt2}\begin{pmatrix}1&0\\0&-1\end{pmatrix},\qquad
 B^2=\frac1{\sqrt2}\begin{pmatrix}0&1\\1&0\end{pmatrix}.
\]
Here $B^0=B^{\mathrm{tr}}$, while $B^1,B^2$ are traceless. Since
$\nabla^*\nabla(\phi_\ell B^s)=\lambda_\ell\phi_\ell B^s$,
the three normalized tensor modes have the same eigenvalue at each
$\ell$ but different weights in (\ref{eq:C}). With the original
parameters $\sigma,\mu_{\mathrm{cov}}>0$, $\alpha\geq-1$, $p>8$, set
\begin{equation}
 \begin{aligned}
 h(X)&=\sum_{\ell,s}\beta_\ell^s B^s e^{ik_\ell\cdot X},
 &\beta_{-\ell}^s&=\overline{\beta_\ell^s},\\
 \gamma_0&=2(1+\alpha),\quad \gamma_1=\gamma_2=2,
 &\omega_\ell&=\frac{\sigma^2}{\mathcal V}
                       (\lambda_\ell+\mu_{\mathrm{cov}}^2)^{-p}.
 \end{aligned}
 \label{eq:torus-modes}
\end{equation}
For one representative of each nonzero pair $\{\ell,-\ell\}$,
the real cosine and sine modes give
$\beta_\ell^s=\sqrt{\gamma_s\omega_\ell/2}\,(\xi_{\cos}-i\xi_{\sin})$
with independent standard normals for each pair and polarization;
the constant mode is a single real normal of variance
$\gamma_s\omega_0$. Thus the conjugated covariance pairs equal
transfers, while the bilinear covariance pairs opposite ones:
\begin{equation}
 \mathbb E[\beta_\ell^s\overline{\beta_r^t}]
   =\gamma_s\omega_\ell\delta_{\ell,r}\delta_{st},\qquad
 \mathbb E[\beta_\ell^s\beta_r^t]
   =\gamma_s\omega_\ell\delta_{\ell,-r}\delta_{st}.
 \label{eq:torus-pairing}
\end{equation}
The $1/\mathcal V$ in $\omega_\ell$ arises because
(\ref{eq:torus-modes}) uses unnormalized exponentials.
The scalar spectral construction on tori is discussed in
\cite[Sec.~3]{borovitskiy2020}; the tensor weights here follow
specifically from (\ref{eq:C}).

Pairing the fields at $X,Y$ leaves the phase $e^{ik_\ell\cdot(X-Y)}$.
The polarization identity in Appendix \ref{app:flat-covariance}
therefore gives
\begin{equation}
 \begin{aligned}
 C_p(X,Y)&=\frac1{\mathcal V}\sum_\ell
 \frac{e^{ik_\ell\cdot(X-Y)}}{(\lambda_\ell+\mu_{\mathrm{cov}}^2)^p},\\
 C_{ij,kl}(X,Y)&=\sigma^2C_p(X,Y)
  (\delta_{ik}\delta_{jl}+\delta_{il}\delta_{jk}+\alpha\delta_{ij}\delta_{kl}).
 \end{aligned}
 \label{eq:torus-bitensor}
\end{equation}
The scalar kernel carries all the spatial dependence. Its coincidence
value fixes the scale $\Gamma_0=\sum_\ell\omega_\ell=\sigma^2 C_p(X,X)$.
The double trace counts only $B^0$, whose trace is $\sqrt2$;
the tensor norm counts all three unit polarizations. Consequently
\begin{equation}
 v_q=\mathbb E[q(X)^2]=2\gamma_0\Gamma_0=4(1+\alpha)\Gamma_0,\qquad
 v_r=\mathbb E[r(X)]=\sum_{s=0}^2\gamma_s\Gamma_0=(6+2\alpha)\Gamma_0 .
 \label{eq:torus-moments}
\end{equation}

\subsection{Metric vertices and the renormalized energy}

For a transfer mode $\chi_{\ell,s}(X)=B^se^{ik_\ell\cdot X}$, set
$\vartheta_s=\operatorname{tr}B^s$. The derivative on $\phi_m$
gives $ik_m$, the outer divergence in (\ref{eq:V1}) gives
$i(k_m+k_\ell)$, and the trace Laplacian gives
$-\lambda_\ell\vartheta_s$. Fourier orthogonality consequently yields
\begin{equation}
 \langle\phi_n,V^{(1)}[\chi_{\ell,s}]\phi_m\rangle
  =\delta_{n,m+\ell}W_s(n,m),\qquad
 W_s(n,m)=-k_n^TB^sk_m-\tfrac14\vartheta_s\lambda_{n-m}.
 \label{eq:torus-Wvertex}
\end{equation}
For the principal function it is useful to take the diagonal in the
natural measure. The operator pencil
$A_\varepsilon(E)=-\partial_i(\rho_\varepsilon g_\varepsilon^{ij}\partial_j)
 -E\rho_\varepsilon=J_\varepsilon(\widetilde H_\varepsilon-E)J_\varepsilon$
has the natural Green function as its inverse kernel relative to
$d^2X$. Its first vertex comes from
$(\rho g^{-1})_1=qI/2-h$ and $\rho_1=q/2$:
\begin{equation}
 \begin{aligned}
 \mathsf P_s(n,m;E)
 &=-k_n^TB^sk_m+\tfrac12\vartheta_s(k_n\cdot k_m-E)\\
 &=W_s(n,m)+\tfrac14\vartheta_s[d_n(E)+d_m(E)] .
 \end{aligned}
 \label{eq:torus-pencil}
\end{equation}
It has the same transfer delta as (\ref{eq:torus-Wvertex}).
In particular $\mathsf P_0=-E/\sqrt2$. The pencil already accounts
for the two natural endpoint factors; adding a further source
correction would count them twice.

The linear inverse coefficient is $-R_0 A_1 R_0$. Its minus sign
reverses the order of the two energies in the principal response.
With $n=m+\ell$ in each summand, one obtains
\begin{align}
 \Phi_1[h](E)&=\sum_{\ell,s}\beta_\ell^s e^{ik_\ell\cdot a}p_s(\ell;E),
 \notag\\
 p_s(\ell;E)&=\frac1{\mathcal V}\sum_m
  \big[\mathsf P_s(n,m;E)r_n(E)r_m(E)
   -\mathsf P_s(n,m;E_R)r_n(E_R)r_m(E_R)\big],\label{eq:torus-linear-Phi}\\
 p_s'(\ell;E)&=\frac1{\mathcal V}\sum_m r_n(E)r_m(E)
 \big[-\tfrac12\vartheta_s+\mathsf P_s(n,m;E)(r_n(E)+r_m(E))\big].
 \label{eq:torus-linear-derivative}
\end{align}
At fixed transfer the grouped difference is $O_\ell(|m|^{-4})$ at
large $|m|$; the individual traceless sums need not converge
absolutely. The reference is held fixed, whereas both the physical
vertex and its two resolvents must be differentiated. Simultaneous
momentum reversal shows that $p_s,p_s'$ are real and even in $\ell$.
Write $p_s(\ell),p_s'(\ell)$ for their values at $E_0$. Then
$E_1[h]=-\Phi_1[h](E_0)/D=\sum_{\ell,s}\beta_\ell^s
 e^{ik_\ell\cdot a}e_s(\ell)$, with $e_s(\ell)=-p_s(\ell)/D$.

At second order take two independent transfers $(\ell,s),(r,t)$
and put $B=B^s$, $C=B^t$, $t_B=\operatorname{tr}B$,
$t_C=\operatorname{tr}C$, $n=m+\ell+r$. Polarizing the density
and inverse metric gives the coefficients of $\rho_2$ and
$(\rho g^{-1})_2$, after removal of their common Fourier phase:
\begin{equation}
 \begin{aligned}
 S_{BC}&=(BC+CB)/2,\qquad d_{BC}=t_Bt_C/8-\operatorname{tr}(BC)/4,\\
 M_{BC}&=S_{BC}-(t_BC+t_CB)/4+d_{BC}I,\qquad
 D_{BC}(n,m;E)=k_n^TM_{BC}k_m-E d_{BC}.
 \end{aligned}
 \label{eq:torus-direct-pencil}
\end{equation}
Here $D_{BC}$ is the direct quadratic pencil vertex. The other
contribution has two linear insertions, with intermediate particle
index $m+r$ or $m+\ell$ according to their order. Suppress the
common energy $E$ in $r_j,\mathsf P_s$ on the right and set
\begin{equation}
 \begin{aligned}
 \mathsf N_{st}^{\ell r}(m;E)=r_nr_m\big[&
 \tfrac12\mathsf P_s(n,m+r)r_{m+r}\mathsf P_t(m+r,m)
 \\[-2pt]
 &+\tfrac12\mathsf P_t(n,m+\ell)r_{m+\ell}\mathsf P_s(m+\ell,m)
          -D_{BC}(n,m;E)\big].
 \end{aligned}
 \label{eq:torus-quadratic-summand}
\end{equation}
The corresponding natural diagonal gives
\begin{equation}
 \Phi_2[\chi_{\ell,s},\chi_{r,t}](E)
 =\frac{e^{i(k_\ell+k_r)\cdot a}}{\mathcal V}
   \sum_m\big[\mathsf N_{st}^{\ell r}(m;E_R)-\mathsf N_{st}^{\ell r}(m;E)\big].
 \label{eq:torus-quadratic-Phi}
\end{equation}
The two halves implement symmetric polarization of the coefficient
of $\varepsilon^2$; there is no further factorial. The subtraction
in (\ref{eq:torus-quadratic-Phi}) is made on the complete summand
before taking the cutoff away.

Only now does (\ref{eq:torus-pairing}) impose $r=-\ell$, $t=s$.
The source phase becomes one, $m=n$, and reversing the dummy
$\ell$ in one ordering makes their sums equal. Write
$N=\lambda_n$, $P=\lambda_{n-\ell}$. The trace squared vertex has
weight $(1+\alpha)E^2$, and the two traceless ones give
$2\sum_{s=1}^2(k_n^TB^sk_{n-\ell})^2=NP$. In the direct term
$D_{B^0B^0}=0$ and $D_{B^sB^s}(n,n;E)=(N+E)/4$ for $s=1,2$.
Thus the combined summand is proportional to
$[NP+(1+\alpha)E^2]r_{n-\ell}(E)-(N+E)$. Using
$P r_{n-\ell}(E)=1+E r_{n-\ell}(E)$ inside that bracket gives
\begin{equation}
 \begin{aligned}
 N_n(E)&=E r_n(E)^2\sum_\ell\omega_\ell
     \big[(\lambda_n+(1+\alpha)E)r_{n-\ell}(E)-1\big],\\
 \mathcal H(E)&=\mathcal V^{-1}\sum_n N_n(E),\qquad
 \overline\Phi_2(E)=\mathcal V^{-1}\sum_n[N_n(E_R)-N_n(E)]
                   =\mathcal H(E_R)-\mathcal H(E).
 \end{aligned}
 \label{eq:torus-mean-Phi}
\end{equation}
The bracket in $N_n$ is $O_E(1+\lambda_\ell)$ uniformly in $n$
because $\lambda_n\leq2(\lambda_{n-\ell}+\lambda_\ell)$.
Thus $\sum_n r_n(E)^2<\infty$ and
$\sum_\ell\omega_\ell(1+\lambda_\ell)<\infty$ ensure convergence
after this cancellation.

For the moving zero the two remaining contractions are
\[
 A_{PP'}=\sum_{\ell,s}\gamma_s\omega_\ell p_s(\ell)p_s'(\ell),
 \qquad A_{PP}=\sum_{\ell,s}\gamma_s\omega_\ell p_s(\ell)^2.
\]
For example, $\mathbb E[\Phi_1\Phi_1']$ pairs $p_s(\ell)$ with
$p_s'(-\ell)=p_s'(\ell)$ and cancels their source phases.
The three terms of (\ref{eq:E2}) now give
\begin{equation}
 \boxed{\displaystyle
 \overline E_2=-\frac{\overline\Phi_2(E_0)}{D}
    +\frac{A_{PP'}}{D^2}-\frac{\Phi_0''(E_0)A_{PP}}{2D^3}.}
 \qquad V_E=\mathbb E[E_1^2]=\frac{A_{PP}}{D^2}.
 \label{eq:torus-energy-coeff}
\end{equation}

\subsection{The moving Green column and its normalization}

The natural diagonal suffices for the energy. For the state we need
the transported column at distinct endpoints, so the vertex is
$W_s$, not $\mathsf P_s$. Inserting it between free resolvents
fixes the incoming index to $n-\ell$. Separating the source phase
from the dependence on $z$ gives
\begin{equation}
 \begin{aligned}
 G_1[\chi_{\ell,s}](E;X,a)
 &=\frac{e^{ik_\ell\cdot a}}{\mathcal V}
       \sum_n e^{ik_n\cdot z}g^s_{n,\ell}(E),\\
 g^s_{n,\ell}(E)&=-W_s(n,n-\ell)r_n(E)r_{n-\ell}(E),\qquad
 g^{s\prime}_{n,\ell}(E)=g^s_{n,\ell}(E)[r_n(E)+r_{n-\ell}(E)] .
 \end{aligned}
 \label{eq:torus-green-linear}
\end{equation}
In particular the derivative here differentiates only the resolvents.
Following the energy adds $E_1G_0'$ to $G_1[h]$ as in (\ref{eq:F}).
For the rest of the state calculation unmarked resolvents and
derivatives are at $E_0$. The Fourier coefficient of the moving
linear column and its overlap with $F_0$, with their source phase
removed, are respectively
\begin{equation}
 \mathcal T^s_{n,\ell}=g^s_{n,\ell}(E_0)+e_s(\ell)r_n^2,\qquad
 b_s(\ell)=\frac1{\mathcal V}\sum_n r_n\mathcal T^s_{n,\ell}.
 \label{eq:torus-moving-linear}
\end{equation}
The second identity is Parseval's formula. The overlap is extended
from real fields by linearity; taking the real part of each complex
mode separately would lose its source phase. On real fields
$Q_1=2\operatorname{Re}\langle F_0,F_1\rangle_g$; the resulting
normalized mode response is
\begin{equation}
 \begin{aligned}
 W_\ell^s(z)&=\frac1{\mathcal V\sqrt{Q_0}}\sum_n e^{ik_n\cdot z}
   \left(\mathcal T^s_{n,\ell}-\frac{b_s(\ell)}{Q_0}r_n\right),\\
 \psi_1[h](X)&=\sum_{\ell,s}\beta_\ell^s e^{ik_\ell\cdot a} W_\ell^s(z).
 \end{aligned}
 \label{eq:torus-normalized-linear}
\end{equation}
Here $W_\ell^s(z)$ is a wavefunction, whereas $W_s(n,m)$ in
(\ref{eq:torus-Wvertex}) is a Hamiltonian matrix element.

For the quadratic column the two orderings have precisely the
intermediate momenta in (\ref{eq:torus-quadratic-summand}), with
$\mathsf P_s,\mathsf P_t$ replaced by $W_s,W_t$.
The direct transported insertion is obtained from (\ref{eq:V2}):
for $K=k_\ell+k_r$ its vertex is
\begin{equation}
 \Theta_{BC}=k_n^TS_{BC}k_m+\tfrac18|K|^2\operatorname{tr}(BC)
 +\tfrac18(t_C K^TBk_r+t_B K^TCk_\ell)
 -\tfrac1{16} t_Bt_C\,k_\ell\cdot k_r .
 \label{eq:torus-direct-transport}
\end{equation}
It replaces $D_{BC}$ with the same minus sign. After Gaussian
pairing, $n=m$ and this vertex becomes
$\lambda_n/2+\vartheta_s^2\lambda_\ell/16$ since $(B^s)^2=I/2$.
For the two linear insertions the trace vertex is
$W_0(n,n-\ell)=-(N+P)/(2\sqrt2)$, while the traceless square again
gives $NP$. Summing the three weights gives the Fourier coefficient
of the mean fixed-energy column:
\begin{equation}
 \begin{aligned}
 \overline g_{2,n}(E)=r_n(E)^2\sum_\ell\omega_\ell\bigg\{&
 \left[NP+\tfrac{1+\alpha}{4}(N+P)^2\right]r_{n-\ell}(E)\\
 &-(3+\alpha)N-\tfrac{1+\alpha}{4}\lambda_\ell\bigg\},
 \quad N=\lambda_n,\quad P=\lambda_{n-\ell}.
 \end{aligned}
 \label{eq:torus-green-quadratic}
\end{equation}
This is a column coefficient, not an unrenormalized diagonal value.
At the moving zero, (\ref{eq:F}) has four terms:
$G_2[h,h]+E_1G_1'[h]+E_2G_0'+\tfrac12E_1^2G_0''$.
As $r_n'=r_n^2$ and $r_n''=2r_n^3$, the mean moving column is
$\overline F_2(z)=\mathcal V^{-1}\sum_n e^{ik_n\cdot z}\overline F_{2,n}$
with
\begin{equation}
 \overline F_{2,n}=\overline g_{2,n}(E_0)
 +\sum_{\ell,s}\gamma_s\omega_\ell e_s(\ell)g^{s\prime}_{n,\ell}(E_0)
 +\overline E_2 r_n^2+V_Er_n^3 .
 \label{eq:torus-moving-quadratic}
\end{equation}
The mixed term initially contains $g^{s\prime}_{n,-\ell}$.
Reversing the dummy transfer is legitimate because $e_s$ and
$\omega_\ell$ are even; it requires no parity in $\ell$ of an
individual column coefficient at fixed $n$.

It remains to normalize each realization before averaging. Put
$b[h]=Q_1[h]/2$. The square of $b[h]$, its product with $F_1$,
the norm square of $F_1$, and the overlap of $F_2$ with $F_0$
give the following four Fourier contractions:
\begin{equation}
 \begin{aligned}
 B_Q&=\sum_{\ell,s}\gamma_s\omega_\ell b_s(\ell)^2,
 &K_{Q,n}&=\sum_{\ell,s}\gamma_s\omega_\ell b_s(\ell)\mathcal T^s_{n,\ell},\\
 H_Q&=\frac1{\mathcal V}\sum_{n,\ell,s}\gamma_s\omega_\ell
                   |\mathcal T^s_{n,\ell}|^2,
 &I_Q&=\frac1{\mathcal V}\sum_n r_n\overline F_{2,n}.
 \end{aligned}
 \label{eq:torus-norm-data}
\end{equation}
Here $\mathbb E Q_1^2=4B_Q$; $K_{Q,n}$ is the $n$th coefficient
of $\mathbb E[b[h]F_1[h]]$. The overlap $b_s$ is even by simultaneous
reversal of $n,\ell$. Parseval gives
$\mathbb E Q_2=\mathbb E(\|F_1\|_g^2+2\operatorname{Re}
\langle F_0,F_2\rangle_g)=H_Q+2I_Q$ in the chosen real phase.
Substitution in (\ref{eq:psi-coefficients}) yields the full mean
quadratic response
\begin{equation}
 \overline\psi_2(z)=\frac{1}{\mathcal V\sqrt{Q_0}}\sum_n e^{ik_n\cdot z}
 \left[\overline F_{2,n}-\frac{K_{Q,n}}{Q_0}
       +\left(\frac{3B_Q}{2Q_0^2}-\frac{H_Q+2I_Q}{2Q_0}\right)r_n\right].
 \label{eq:torus-mean-psi-coeff}
\end{equation}
The source factor at $a$ has already canceled in
(\ref{eq:normalized-column}). The density at the observation point
still enters when the normalized state is transported back.

\subsection{The six ensemble observables}

Two pointwise contractions complete the calculation. Conjugating one
linear amplitude in (\ref{eq:torus-normalized-linear}) uses the
equal-transfer covariance. Multiplying it instead by
$q(X)=\sum_{\ell,s}\vartheta_s\beta_\ell^s e^{ik_\ell\cdot X}$
uses the opposite-transfer covariance, leaving only the trace
polarization and a relative phase:
\begin{equation}
 \begin{aligned}
 V_\psi(z)&=\mathbb E|\psi_1[h](X)|^2
      =\sum_{\ell,s}\gamma_s\omega_\ell |W_\ell^s(z)|^2,\\
 M_q(z)&=\mathbb E[q(X)\psi_1[h](X)]
      =\sqrt2\,\gamma_0\sum_\ell\omega_\ell
                   e^{-ik_\ell\cdot z}W_\ell^0(z).
 \end{aligned}
 \label{eq:torus-Vpsi-Mq}
\end{equation}
Although $\mathbb E\psi_1=0$, its mean square contributes to the
density. The volume corrections in (\ref{eq:mean-natural-psi}) and
(\ref{eq:mean-natural-density}) follow from (\ref{eq:torus-moments}):
$v_q/32+v_r/8=(7+3\alpha)\Gamma_0/8$ for the amplitude and
$v_q/8+v_r/4=(2+\alpha)\Gamma_0$ for the scalar density.

We use $[2]$ and the truncation $\mathsf T_2$ of
Section~\ref{sec:energy-statistics}. In the variance
of the quadratic energy polynomial this removes precisely
$\varepsilon^4\operatorname{Var}(E_2[h,h])$, since the Gaussian
cubic moment vanishes. With
$\overline E_2$, $\overline\psi_2$, $V_\psi$, and $M_q$ given by
(\ref{eq:torus-energy-coeff}), (\ref{eq:torus-mean-psi-coeff}), and
(\ref{eq:torus-Vpsi-Mq}), the six results are as follows. On their
right-hand sides the wavefunctions and densities are evaluated at
$z=X-a\ne0$:
\begin{align}
 \mathbb E[E_\varepsilon^{[2]}]
 &=E_0+\varepsilon^2\overline E_2 ,
 \label{eq:torus-final-energy}\\
 \operatorname{Var}(E_\varepsilon^{[2]})
 &=\varepsilon^2 V_E,\qquad
 V_E=\frac1{D^2}\sum_\ell\omega_\ell
   \big[2(1+\alpha)p_0(\ell)^2+2p_1(\ell)^2+2p_2(\ell)^2\big],
 \label{eq:torus-final-variance}\\
 \mathbb E[\widetilde\psi_\varepsilon^{[2]}(X)]
 &=\psi_0+\varepsilon^2\overline\psi_2 ,
 \label{eq:torus-final-transported-state}\\
 \mathbb E[(\psi_\varepsilon^{\rm nat})^{[2]}(X)]
 &=\psi_0+\varepsilon^2
   \left[\overline\psi_2-\tfrac14 M_q+\tfrac{7+3\alpha}{8}\Gamma_0\psi_0\right],
 \label{eq:torus-final-natural-state}\\
 \mathbb E|\widetilde\psi_\varepsilon^{[2]}(X)|^2
 &=|\psi_0|^2+\varepsilon^2
   \big[V_\psi+2\operatorname{Re}(\overline{\psi_0}\,\overline\psi_2)\big],
 \label{eq:torus-final-transported-density}\\
 \mathbb E|(\psi_\varepsilon^{\rm nat})^{[2]}(X)|^2
 &=|\psi_0|^2+\varepsilon^2
   \big[V_\psi+2\operatorname{Re}(\overline{\psi_0}\,\overline\psi_2)
   \notag\\[-2pt]
 &\hspace{23mm}
   -\operatorname{Re}(\overline{\psi_0}M_q)+(2+\alpha)\Gamma_0|\psi_0|^2\big],
 \label{eq:torus-final-natural-density}
\end{align} where we discard $\varepsilon^3$ and $\varepsilon^4$ orders. 

Translation invariance has different consequences for the energy and
the state. In (\ref{eq:torus-final-energy})--(\ref{eq:torus-final-variance})
the source phases cancel entirely; in the spatial observables the
point interaction remains the origin of the relative coordinate $X-a$.
The side lengths still enter every reciprocal lattice momentum, so
there is no assumption of rotational isotropy. At $\alpha=-1$ the
trace sector and $M_q$ vanish, but the two traceless polarizations
remain. In particular their contribution to $v_r$ changes the
volume density at second order even for a trace-free perturbation.
The mean shift in (\ref{eq:torus-energy-coeff}) has no prescribed sign.

The mean of individually normalized amplitudes in
(\ref{eq:torus-final-transported-state}) need not be a normalized
state. For the probability density, on the other hand,
(\ref{eq:averaged-normalization}) gives
$\int_{T^2}[V_\psi+2\operatorname{Re}(\overline{\psi_0}\,
\overline\psi_2)]\,d^2z=0$. Thus (\ref{eq:torus-final-transported-density})
integrates to one through this order. The natural scalar density in
(\ref{eq:torus-final-natural-density}) is different because the
measure also fluctuates: pathwise
$|\psi_\varepsilon^{\rm nat}|^2d\mu_{g_\varepsilon}
 =|\widetilde\psi_\varepsilon|^2d^2X$. The density and its random
volume factor must be multiplied before taking that expectation.

These results concern Taylor coefficients. The Gaussian pairings
are exact for a finite metric-mode sum; their continuum use here
is under (\ref{eq:deterministic-continuity}), with the local
evaluation bounds away from $a$ stated in Section \ref{sec:conditions}.
Spatial Green series are understood in $L^2$ or by local heat
summation. The convergence of these lattice contractions follows from
the deterministic continuity estimates and the Gaussian
Sobolev summability discussed in
Section~\ref{sec:conditions}.2.

\section{Consistency checks and analytic conditions}
\label{sec:conditions}

\subsection{Normalization identities}

The deterministic responses satisfy
$2\operatorname{Re}\langle\psi_0,\psi_1[h]\rangle_g=0$.
A direct bilocal check also verifies the second-order identity.
After testing the tensor slots, (\ref{eq:W}) gives
\begin{align}
\operatorname{Re}\langle\mathcal W_{ij}(\cdot;y),
                      \mathcal W_{kl}(\cdot;z)\rangle_g
 &=\frac1{Q_0}\left[
 H_{ij,kl}(y,z)-\frac{b_{ij}(y)b_{kl}(z)}{Q_0}\right].
\label{eq:W-norm}
\end{align}
Independently using (\ref{eq:Z}) gives
\begin{align}
2\operatorname{Re}\langle\psi_0,\mathcal Z_{ij,kl}\rangle_g
 &=\frac1{Q_0}\left[
 2u_{ij,kl}-\frac{2b_{ij}b_{kl}}{Q_0}
 +\frac{3b_{ij}b_{kl}}{Q_0}-d_{ij,kl}\right]\notag\\
 &=\frac1{Q_0}\left[
 -H_{ij,kl}+\frac{b_{ij}b_{kl}}{Q_0}\right].
\label{eq:Z-norm}
\end{align}
The two right-hand sides cancel. First pairing with $h\otimes h$
and then with $C$ proves respectively
\begin{align}
\|\psi_1[h]\|_g^2+
       2\operatorname{Re}\langle\psi_0,\psi_2[h,h]\rangle_g&=0,
\notag\\
\mathbb E\|\psi_1[h]\|_g^2+
       2\operatorname{Re}\langle\psi_0,\mathbb E[\psi_2]\rangle_g&=0.
\label{eq:averaged-normalization}
\end{align}
This is the cancellation between the two terms in the second-order
mean density after integration over $X$. The mean amplitude itself instead satisfies
\[
\mathsf T_2
\left\|\mathbb E[
\widetilde\psi_\varepsilon^{[2]}]\right\|_g^2
=
1-\varepsilon^2\mathbb E\|\psi_1\|_g^2.
\]

At $\alpha=-1$, every mode of nonzero covariance weight is
traceless, so $q=0$
almost surely as a continuous field. Therefore $v_q=M_q=0$ and
the trace-dependent contacts disappear, while $r$ and the
remaining quadratic responses can survive. At $\alpha=1$ the
trace weight is $4$ and the traceless weight is $2$.
The flat factorization (\ref{eq:C-flat}) then gives
$v_q=v_r=8\sigma^2C_p(X,X)$.

\subsection{Infinite-dimensional contractions}

Fix the smooth compact surface and potential of
Section~\ref{sec:setting}, the source $a$, and the simple zero
\eqref{eq:chosen-zero}. Write $\mathsf B=H^6(M,S^2T^*M;\mathbb R)$,
also denoted by $B$ below. Let $I$ be a compact interval containing
$E_0$ with $\max\{\sup I,E_R\}<\inf\operatorname{spec}H_0$.
The continuity and summability hypotheses of the contraction rule
in Section~\ref{sec:covariance} are both satisfied here.
Specifically, Appendix~\ref{app:response-continuity} proves, for
$u,v\in\mathsf B$,
\begin{equation*}
\boxed{\begin{aligned}
 |\Phi_1[u](E)|+|\Phi_1'[u](E)| &\leq C_I\|u\|_{H^6},\\
 |\Phi_2[u,v](E)| &\leq C_I\|u\|_{H^6}\|v\|_{H^6},\\
 \|F_1[u]\|_g+\|\psi_1[u]\|_g &\leq C\|u\|_{H^6},\\
 \|F_2[u,v]\|_g+\|\psi_2[u,v]\|_g
 &\leq C\|u\|_{H^6}\|v\|_{H^6}.
\end{aligned}}
\tag{H}\label{eq:deterministic-continuity}
\end{equation*}
Here $C_I$ is uniform for $E\in I$, the column coefficients are taken
at $\varepsilon=0$ along the energy branch through $E_0$, and the constants may
depend on the fixed background and renormalization data but not on
$u,v$. These estimates give continuous linear and bilinear extensions
to $\mathsf B$ and $\mathsf B\times\mathsf B$ by density, with scalar
principal responses and $L^2(M,d\mu_g)$ column values. They concern
the response maps, not the choice of Gaussian law.
Since $D\ne0$, (\ref{eq:E1}) and (\ref{eq:E2}) give the energy
bounds in the form needed for contraction:
\begin{align}
|E_1[u]|+\|F_1[u]\|_g+\|\psi_1[u]\|_g&\leq K\|u\|_B,\notag\\
|E_2[u,v]|+\|F_2[u,v]\|_g+\|\psi_2[u,v]\|_g
 &\leq K\|u\|_B\|v\|_B .
\label{eq:response-hypothesis}
\end{align}
For every $K'\Subset M\setminus\{a\}$ the column and state bounds
also hold with the $C(K')$ norm and constants depending on $K'$.
This follows by localizing the resolvent equation twice, not by
evaluating an $L^2$ limit.

In the spectral norm $\|e_A\|_B^2=(1+\kappa_A)^6$. Thus
\eqref{eq:response-hypothesis} and \eqref{eq:Gaussian-Sobolev} give
\begin{equation}
\sum_Ac_A|E_2[e_A,e_A]|
+\sum_Ac_A\|\psi_2[e_A,e_A]\|_g
 \leq K\sum_Ac_A(1+\kappa_A)^6<\infty.
\label{eq:convergence}
\end{equation}
The same majorant, up to a constant, controls the variance sums.
Indeed $h_N\to h$ in $L^2(\Omega;B)$ by
\eqref{eq:Gaussian-Sobolev}. For any bounded bilinear response
$P:B\times B\to Y$, with $Y$ the indicated target space,
\[
 \mathbb E\|P[h,h]-P[h_N,h_N]\|_Y
 \leq \|P\|\,\|h-h_N\|_{L^2(\Omega;B)}
 \big(\|h\|_{L^2(\Omega;B)}+\|h_N\|_{L^2(\Omega;B)}\big).
\]
This follows by subtracting one argument at a time and applying
Cauchy--Schwarz. A bounded linear response converges in mean square.
For quadratic variances the same argument uses fourth moments:
$\mathbb E\|h-h_N\|_B^4\le
3(\sum_{A>N}c_A\|e_A\|_B^2)^2$ by orthogonality and the Gaussian
fourth moment, first for finite tails and then by monotone convergence.
Products of two $L^2(M)$ columns take values in $L^1(M)$; on $K'$
we use multiplication in $C(K')$. The continuous embedding
$B\hookrightarrow C^0(M,S^2T^*M)$ also controls $q$, the
quadratic volume terms and the mixed contraction \eqref{eq:Mq}.
Thus the finite Gaussian identities pass to all the coefficient
averages in Sections~\ref{sec:energy-statistics}--\ref{sec:torus-application}.

Equivalently, $\sum_A c_A e_A\otimes e_A$ converges in the
projective tensor norm since $\sum_A c_A\|e_A\|_B^2<\infty$.
Its pairing with a continuous bilinear map defines the contraction
of the tested kernel with $C$. In particular, differentiated delta
terms act on the modes before the limit. On the torus the same
argument uses real sine and cosine pairs, or their equivalent
complex form \eqref{eq:torus-pairing}.

For the column part, Appendix~\ref{app:response-continuity} uses
$\delta_a\in H^{-2}$ and the resolvent $R_k(E):H^{-2}\to L^2_g$.
At the background metric the insertions $V^{(1)}[u]$ and
$V^{(2)}[u,v]$ act from $L^2_g$ to $H^{-2}$ by transposition.
Thus each coefficient in \eqref{eq:R-expansion}, applied to
$\delta_a$, lies in $L^2_g$.

The separate short-time input for the heat representation is
uniform in $a\in M$ and on a sufficiently small $H^6$-ball about
the fixed metric:
\begin{align}
|\kappa_1[u](t)|&\leq Kt^{-1}\|u\|_B,\notag\\
|\kappa_2[u,v](t)|&\leq Kt^{-1}\|u\|_B\|v\|_B,
\qquad 0<t\leq1,
\label{eq:heat-hypothesis}
\end{align}
Here the variations at a neighboring metric are defined by the first
derivative and half-Hessian there. Appendix~\ref{app:response-continuity}
proves \eqref{eq:heat-hypothesis} by a holomorphic semigroup
estimate and identifies the coefficients at $g$ with
\eqref{eq:kappa}. Since $w_E$ and $\partial_E w_E$ are $O_I(t)$
at zero, the complete subtracted integrands and their first energy
derivatives are bounded there. At infinity the appendix gives a
common integrable majorant by controlling the semigroup on a complex
metric neighborhood. This justifies \eqref{eq:Phi-expansion};
the column and state estimates follow separately from the resolvent.
The condition $p>8$ supplies the summability, not these deterministic
bounds.

\subsection{Statistical interpretation of the response coefficients}

The dependence of the deterministic observables on the
metric perturbation is analytic in a sufficiently small
neighbourhood of the background metric. The derivatives
at the background, however, define continuous linear and
bilinear maps on the whole space $\mathsf B$.

Although individual realisations of the Gaussian field may
have arbitrarily large $H^6$ norms, the estimates
\eqref{eq:deterministic-continuity} and
\eqref{eq:response-hypothesis} show that the first- and
second-order responses grow at most linearly and
quadratically, respectively, in these norms. In particular,
\[
\mathbb E|E_1[h]|^2
\leq C^2\mathbb E\|h\|_B^2<\infty,
\qquad
\mathbb E|E_2[h,h]|
\leq C\mathbb E\|h\|_B^2<\infty.
\]
Analogous estimates hold for the Green-column and
normalised-state responses. Thus the unboundedness of the
Gaussian field in $\mathsf B$ does not obstruct the
convergence of the coefficient contractions.

The ensemble averages considered here are those of the
deterministic Taylor coefficients and their products through
second order. They are taken with respect to the original
Gaussian measure, without restricting the field to a
bounded subset of $\mathsf B$.

\subsection{Finite-mode consistency check}

A Fourier Galerkin calculation on the flat torus of side $2\pi$
used nine free modes, $n_1,n_2\in\{-1,0,1\}$, and a
$32\times32$ quadrature grid. The potential was
$U=0.35+0.12\cos X^1-0.07\sin X^2$, with
$a=(0.3,0.7)$, $E_0=-0.8$, $E_R=-2$.
The finite renormalized principal function retained the natural
source-density factor. The covariance cutoff comprised the
constant mode and the real sine/cosine pairs at
$(1,0),(0,1),(1,1),(1,-1)$, in all three fibre channels.
Its parameters were $\sigma=1$, $\mu_{\mathrm{cov}}=1.5$,
$p=9$, and $\alpha=0.4$.

The deterministic responses were evaluated independently in
orthonormal trace/traceless and component tensor bases.
Quadratic coefficients were recovered by polarization.
The two covariance contractions gave
\begin{align}
\mathbb E[E_2]&=-4.573271167974647\times10^{-6},
 &V_E&=2.613347381009467\times10^{-6}.
\label{eq:numerical-values}
\end{align}
Their basis-comparison residuals were
$7.62\times10^{-21}$ and $2.54\times10^{-21}$;
the mean second-order wavefunction differed in $L^2$ by
$1.37\times10^{-20}$. The averaged probability-normalization
residual was $5.93\times10^{-21}$.
Appendix \ref{app:numerical} specifies the cutoff construction.
These are consistency checks at a fixed finite cutoff, not
a proof of continuum numerical convergence or of exact
random-metric asymptotics.

\section{Conclusion}
\label{sec:conclusion}

For a renormalized point interaction on a compact surface, the
change in a simple bound state under a linear metric perturbation
can be expressed through second order in a fixed Hilbert space.
The unitary density transport separates the variation of the integration measure
from that of the operator and keeps track of the changing Hilbert space. Its endpoint factors have different roles
in the two observables: the natural diagonal retains the density at
the interaction point, whereas the scalar source factor cancels when
the transported Green column is normalized.

The second-order displacement of the energy depends on three quantities: the
direct quadratic response of the principal function, the energy
derivative of its linear response evaluated along the moving zero,
and the second energy derivative of the unperturbed principal
function. For the wavefunction one needs the full off-diagonal
Green column at the moving energy, together with both orders of its
norm correction. The tensors $\mathcal E,\mathcal W,\mathcal Z$
give spectral expressions for the mean energy coefficient, the
leading energy variance, the mean wavefunction coefficient, and the
averaged density, with the trace and traceless contributions kept
separate. The cancellation required by probability normalization
already holds for the deterministic responses, before contraction
with the covariance.

On a rectangular flat two-torus the calculation reduces to Fourier
vertices and free resolvent denominators. Since the constant tensor
polarizations share the same scalar Laplacian, a single
translation-invariant lattice kernel carries the spatial dependence
of the covariance; the separate trace and traceless weights specify which metric
fluctuations enter each observable. This gives explicit sums for the
mean energy shift and leading variance, for the responses of the
normalized state, and for both averaged probability densities. The
moving energy and the normalization of each Green column survive
the Gaussian average, as does the correlation of the state with the
fluctuating volume at the observation point.

The tensor covariance defines a Gaussian measure, including at the
degenerate endpoint of the trace weight. For finitely many modes the
coefficient averages are exact Gaussian polynomial identities.
The natural diagonal heat-variation estimates
\eqref{eq:heat-hypothesis} hold for every fixed smooth compact
surface by the analytic-semigroup argument in Appendix
\ref{app:response-continuity}; no nonnegative-curvature assumption
is required. The subtracted resolvent, continuation of the simple
zero and normalization of the moving column give all four bounds
in \eqref{eq:deterministic-continuity}. Local elliptic estimates
also control pointwise responses away from $a$. Together with \eqref{eq:Gaussian-Sobolev} these results
justify the infinite-dimensional coefficient contractions
under the standing assumptions. Although the formalism
applies to general compact surfaces, the rectangular flat
two-torus is the only background for which the Gaussian
contractions are explicitly evaluated here. Extensions to
nonflat geometries and further quantum-state observables
remain for future investigation.

$\bold{Acknowledgements;}$ OpenAI's GPT-5 was used primarily to assist with the
derivation of perturbative corrections to the bound-state
energy, normalized wavefunction, and probability density
in terms of the metric perturbation $h$. GPT-6 was
subsequently used to assist with algebraic consistency
checks and the organization and editorial refinement of
the manuscript. The author assumes responsibility for
the mathematical results and their interpretation. Also, O. T. Turgut would like to thank F. Erman for his insightful comments and many discussions regarding singular spectra and its response to various perturbations.

\appendix

\section{Geometric expansions and unitary transport}
\label{app:geometry}

Let $A^i{}_j=g^{ik}h_{kj}$. Matrix inversion and
$\log\det(I+\varepsilon A)=
\varepsilon\operatorname{tr}A-\frac12\varepsilon^2
\operatorname{tr}A^2+O(\varepsilon^3)$ give
(\ref{eq:metric-density}) and
\begin{equation}
s_\varepsilon=\frac14\log\det(I+\varepsilon A)
 =\frac{\varepsilon}4q-\frac{\varepsilon^2}8r
 +O(\varepsilon^3).
\label{eq:s}
\end{equation}
Exponentiating $\pm s_\varepsilon$ yields
(\ref{eq:J-expansion}), while exponentiating $-2s_\varepsilon$
yields (\ref{eq:rho-inverse}). These coefficients depend on
the linear metric path; there is no additional quadratic
metric tensor in the present model.

Using the background connection,
\begin{align}
-\Delta_{g_\varepsilon}f
 &=-\rho_\varepsilon^{-1}\nabla_i
               (\rho_\varepsilon g_\varepsilon^{ij}\nabla_jf),
\notag\\
J_\varepsilon(-\Delta_{g_\varepsilon})J_\varepsilon^{-1}f
 &=-e^{-s_\varepsilon}\nabla_i
  \left[e^{s_\varepsilon}g_\varepsilon^{ij}
               (\nabla_jf-f\nabla_js_\varepsilon)\right].
\label{eq:transport-step}
\end{align}
The product rule produces
\begin{align}
-\nabla_i(g_\varepsilon^{ij}\nabla_jf)
&+\nabla_i(g_\varepsilon^{ij}f\nabla_js_\varepsilon)
 -(\nabla_is_\varepsilon)g_\varepsilon^{ij}\nabla_jf\notag\\
&+f\,g_\varepsilon^{ij}
          (\nabla_is_\varepsilon)(\nabla_js_\varepsilon).
\label{eq:transport-expanded}
\end{align}
The two terms linear in $\nabla f$ cancel by symmetry of
$g_\varepsilon^{ij}$, giving (\ref{eq:exact-transport}).
Substituting (\ref{eq:s}) and the inverse metric gives
\begin{align}
\nabla_i(g_\varepsilon^{ij}\nabla_js_\varepsilon)
 &=\frac{\varepsilon}4\Delta_gq
  +\varepsilon^2\left[-\frac18\Delta_gr
                -\frac14\nabla_i(h^{ij}\nabla_jq)\right]
  +O(\varepsilon^3),\notag\\
g_\varepsilon^{ij}\nabla_is_\varepsilon\nabla_js_\varepsilon
 &=\frac{\varepsilon^2}{16}|\nabla q|_g^2
  +O(\varepsilon^3).
\label{eq:V-check}
\end{align}
Together with the divergence part, these verify
(\ref{eq:V1})--(\ref{eq:V2}) without specializing $U$.

\section{Explicit heat-response and off-diagonal Green kernels}
\label{app:heat}

We state the coefficients at general endpoints $(X,a)$; setting
$X=a$ gives the diagonal tensors in (\ref{eq:heat-pairings}).
For the single insertion define
\begin{equation}
L_s(y)=K_0(t-s;X,y),\qquad
R_s(y)=K_0(s;y,a),\qquad W_s(y)=L_s(y)R_s(y).
\label{eq:heat-LR}
\end{equation}
The smooth positive-time first-response integrand is
\begin{align}
D^{(1)}_{ij}(t,s;X,a;y)
 &=\nabla_{y,(i}L_s\nabla_{y,j)}R_s
      -\frac14g_{ij}(y)\Delta_yW_s,\notag\\
\mathcal A_{ij}(t;y,a)
 &=\int_0^tD^{(1)}_{ij}(t,s;a,a;y)\,ds .
\label{eq:A-explicit}
\end{align}
The Laplacian here is the complete product
\begin{equation}
\Delta_yW_s=(\Delta_yL_s)R_s
       +2(\nabla_y^mL_s)(\nabla_{y,m}R_s)
       +L_s\Delta_yR_s .
\label{eq:Laplacian-product}
\end{equation}

For two insertions set
\begin{equation}
F(y)=K_0(t-s_1;X,y),\quad
P(y,z)=K_0(s_1-s_2;y,z),\quad
G(z)=K_0(s_2;z,a),\quad 0<s_2<s_1<t.
\label{eq:FPG}
\end{equation}
The first integration by parts gives
\begin{align}
C_{ij}(y,z)
 &=-\nabla_{y,i}F\,\nabla_{y,j}P
                    +\frac14g_{ij}(y)\Delta_y(FP),\notag\\
\int_M F V_y^{(1)}P\,d\mu_g(y)
 &=\int_Mh^{ij}(y)C_{ij}(y,z)d\mu_g(y).
\label{eq:heat-C}
\end{align}
This is an integrated identity. The difference of its integrands
is the divergence of
\begin{equation}
Z_y^i=Fh^{ij}\nabla_{y,j}P
 +\frac14\left[FP\nabla_y^iq-q\nabla_y^i(FP)\right].
\label{eq:heat-Zy}
\end{equation}
The second insertion, at $z$, similarly gives
\begin{align}
D^{(11)}_{ij,kl}
 &=-\nabla_{z,k}C_{ij}\,\nabla_{z,l}G
              +\frac14g_{kl}(z)\Delta_z(C_{ij}G).
\label{eq:heat-D11}
\end{align}
For each fixed $y$, the relevant divergence in this step is
\begin{equation}
Z_z^k=C_{ij}h^{kl}\nabla_{z,l}G
 +\frac14\left[C_{ij}G\nabla_z^kq
                         -q\nabla_z^k(C_{ij}G)\right].
\label{eq:heat-Zz}
\end{equation}
Its integral vanishes in $z$ with the tensor factor at $y$
held fixed. No divergence multiplied by an unaccounted
same-point tensor field has been discarded.

The compact expression (\ref{eq:heat-D11}) expands into the
following complete coefficient:
\begin{align}
D^{(11)}_{ij,kl}
={}&(\nabla_{y,i}F)
       (\nabla_{z,k}\nabla_{y,j}P)(\nabla_{z,l}G)\notag\\
&-\frac14g_{kl}(z)(\nabla_{y,i}F)
 \left[(\Delta_z\nabla_{y,j}P)G
 +2(\nabla_{z,m}\nabla_{y,j}P)\nabla_z^mG
 +(\nabla_{y,j}P)\Delta_zG\right]\notag\\
&-\frac14g_{ij}(y)\left[
 (\Delta_yF)\nabla_{z,k}P
 +2(\nabla_y^mF)\nabla_{y,m}\nabla_{z,k}P
 +F\nabla_{z,k}\Delta_yP\right]\nabla_{z,l}G\notag\\
&+\frac1{16}g_{ij}(y)g_{kl}(z)\bigg\{
 \left[(\Delta_yF)\Delta_zP
 +2(\nabla_y^mF)\Delta_z\nabla_{y,m}P
 +F\Delta_z\Delta_yP\right]G\notag\\
&\hspace{13mm}+2\left[
 (\Delta_yF)\nabla_{z,n}P
 +2(\nabla_y^mF)\nabla_{y,m}\nabla_{z,n}P
 +F\nabla_{z,n}\Delta_yP\right]\nabla_z^nG\notag\\
&\hspace{13mm}+\left[
 (\Delta_yF)P+2(\nabla_y^mF)\nabla_{y,m}P
 +F\Delta_yP\right]\Delta_zG\bigg\}.
\label{eq:D11-expanded}
\end{align}
In particular the third contribution includes
$\nabla_{z,l}G$. Every term has indices $i,j$ at $y$ and
$k,l$ at $z$. The identities used in the trace part are
\begin{align}
\nabla_{z,k}\Delta_y(FP)
 &=(\Delta_yF)\nabla_{z,k}P
   +2(\nabla_y^mF)\nabla_{y,m}\nabla_{z,k}P
   +F\nabla_{z,k}\Delta_yP,\notag\\
\Delta_z\Delta_y(FP)
 &=(\Delta_yF)\Delta_zP
   +2(\nabla_y^mF)\Delta_z\nabla_{y,m}P
   +F\Delta_z\Delta_yP.
\label{eq:mixed-products}
\end{align}
Connections on the two pullback bundles over $M\times M$
act independently. The formulas do not commute derivatives
within a single tensor fibre.

For the single $V^{(2)}$ insertion, substituting
(\ref{eq:V2}) and integrating the divergences on the closed
manifold gives the local quadratic expression
\begin{align}
-\int_M L_sV^{(2)}R_s\,d\mu_g
=\int_M\bigg[
&-h^{im}g_{mn}h^{nj}\nabla_iL_s\nabla_jR_s
 +\frac18r\Delta_gW_s\notag\\
&-\frac14h^{ij}\nabla_iW_s\nabla_jq
 -\frac1{16}W_s|\nabla q|_g^2
\bigg]d\mu_g .
\label{eq:V2-local}
\end{align}
A distributional bilocal representative is
\begin{align}
D^{(2)}_{ij,kl}(t,s;X,a;y,z)
={}&-g_{jk}(y)(\nabla_{y,i}L_s(y))
                    (\nabla_{z,l}R_s(z))\delta_g(y,z)\notag\\
&+\frac18g_{ik}(y)g_{jl}(y)
                   \Delta_yW_s(y)\delta_g(y,z)\notag\\
&-\frac14\nabla_{y,i}W_s(y)g_{kl}(z)
                                 \nabla_{y,j}\delta_g(y,z)\notag\\
&+\frac1{16}g_{ij}(y)g_{kl}(z)\nabla_{y,m}
 [W_s(y)g^{mn}(y)\nabla_{y,n}\delta_g(y,z)] .
\label{eq:D2-explicit}
\end{align}
Cross-fibre metric factors in the first two terms are interpreted
only on the diagonal support. In the last two terms, the
derivative acts distributionally. Specifically,
\begin{align}
\int_M \nabla_{y,j}\delta_g(y,z)\,q(z)d\mu_g(z)
 &=\nabla_jq(y),\notag\\
\int_Mq(y)\nabla_m(W_s\nabla^mq)d\mu_g(y)
 &=-\int_MW_s|\nabla q|_g^2d\mu_g(y).
\label{eq:delta-action}
\end{align}
These tested identities reproduce the final two local terms
of (\ref{eq:V2-local}) with their stated signs.
The derivative in the last term also contains both
$W_s\Delta_y\delta_g$ and
$\nabla^nW_s\nabla_{y,n}\delta_g$; neither is omitted.

The diagonal second-order tensors are therefore
\begin{align}
\mathcal B^{(11)}_{ij,kl}(t;y,z;a)
 &=\int_0^t ds_1\int_0^{s_1}ds_2\,
                         D^{(11)}_{ij,kl}(t,s_1,s_2;a,a;y,z),
\notag\\
\mathcal B^{(2)}_{ij,kl}(t;y,z;a)
 &=\int_0^tD^{(2)}_{ij,kl}(t,s;a,a;y,z)\,ds.
\label{eq:B-explicit}
\end{align}
A bilocal representative need not itself be symmetric; its
pairing with $h^{ij}(y)h^{kl}(z)$ is unchanged by symmetrizing
within the tensor pairs and exchanging the two slots.

For $E$ below the free spectrum, the corresponding off-diagonal
Green distributions are
\begin{align}
\mathcal G^{(1)}_{ij}(E;X,a;y)
 &=\int_0^\infty e^{tE}\int_0^t
               D^{(1)}_{ij}(t,s;X,a;y)\,ds\,dt,\notag\\
\mathcal G^{(2)}_{ij,kl}(E;X,a;y,z)
 &=\int_0^\infty e^{tE}\left[
 \int_0^t ds_1\int_0^{s_1}ds_2\,D^{(11)}_{ij,kl}
 +\int_0^t ds\,D^{(2)}_{ij,kl}\right]dt .
\label{eq:G-kernels-complete}
\end{align}
Initially keep each positive heat segment above a common
$\eta>0$, pair with smooth tensors, and then take the cutoff
limit in the $L^2(M,d\mu_g)$ column topology.
Appendix~\ref{app:response-continuity} proves that this tested
limit exists and equals the resolvent expression. The complete
distributions, rather than their individually singular
summands, are the responses. Laplace transformation with the
positive heat segments as variables gives exactly
(\ref{eq:R-expansion}). No additional $1/2$ enters the ordered
term. Differentiating energy inserts powers of $t$ into the
complete integrals.

\section{The complete quadratic energy-response kernel}
\label{app:energy-kernel}

Point evaluations are distributional pairings:
\begin{equation}
q(a)=\int_Mh^{ij}(x)g_{ij}(x)\delta_a^g(x)d\mu_g(x).
\label{eq:q-contact}
\end{equation}
For the energy derivative in (\ref{eq:E2}), define the response
with a frozen denominator:
\begin{align}
\mathcal E'_{ij}(x;a)
 &=\frac1D\int_0^\infty te^{tE_0}
 \left[\mathcal A_{ij}(t;x,a)
   -\frac12g_{ij}(x)\delta_a^g(x)K_0(t;a,a)\right]dt,\notag\\
\Phi_1'[h](E_0)&=-D\int_Mh^{ij}(x)
                                \mathcal E'_{ij}(x;a)d\mu_g(x).
\label{eq:Eprime}
\end{align}
Here the prime on $\mathcal E'$ differentiates the heat weight
in (\ref{eq:E-linear-kernel}), keeping $D$ fixed at $E_0$.
It does not differentiate a putative energy-dependent denominator.

The complete kernel used in (\ref{eq:E-pairings}) is
\begin{align}
\mathcal E_{ij,kl}(x,y;a)
={}&-\frac1D\int_0^\infty w_{E_0}(t)\bigg\{
 \mathcal B^{(11)}_{ij,kl}(t;x,y;a)
 +\mathcal B^{(2)}_{ij,kl}(t;x,y;a)\notag\\
&\quad-\frac14g_{ij}(x)\delta_a^g(x)\mathcal A_{kl}(t;y,a)
       -\frac14\mathcal A_{ij}(t;x,a)g_{kl}(y)\delta_a^g(y)
\notag\\
&\quad+\frac18g_{ij}(x)g_{kl}(y)
             \delta_a^g(x)\delta_a^g(y)K_0(t;a,a)\notag\\
&\quad+\frac14g_{ik}(a)g_{jl}(a)
             \delta_a^g(x)\delta_a^g(y)K_0(t;a,a)
 \bigg\}dt\notag\\
&+\frac12\left[
 \mathcal E_{ij}(x;a)\mathcal E'_{kl}(y;a)
 +\mathcal E'_{ij}(x;a)\mathcal E_{kl}(y;a)\right]\notag\\
&-\frac{\Phi_0''(E_0)}{2D}
                \mathcal E_{ij}(x;a)\mathcal E_{kl}(y;a).
\label{eq:E2-kernel-full}
\end{align}
The two contact--$\mathcal A$ terms pair to
$-q(a)K_1[h]/2$; their factor $1/4$ is the symmetric
representative of the original product. The double-trace
contact gives $q(a)^2K_0/8$, and the crossed-metric contact
gives $r(a)K_0/4$. Metrics at $a$ act only on the product of
point-supported distributions, so no unrelated fibres are
identified away from its support.

The last two lines pair to
$\Phi_1[h]\Phi_1'[h]/D^2$ and
$-\Phi_0''\Phi_1[h]^2/(2D^3)$, using
$\Phi_1[h]=-D\langle h,\mathcal E\rangle$ and
(\ref{eq:Eprime}). This verifies (\ref{eq:E2}) directly.
The heat-time bracket must be retained as a single
reference-subtracted object. Any exchange symmetry of the
bilinear kernel is understood after testing with symmetric
tensor fields.

\section{Green-column normalization and coefficient algebra}
\label{app:normalization}

For any fixed admissible metric and $E$ below its free spectrum,
the semigroup law gives
\begin{align}
\|G_\varepsilon^{\mathrm{nat}}(E;\cdot,a)\|_{g_\varepsilon}^2
 &=\int_0^\infty ds\int_0^\infty du\,e^{(s+u)E}
                 K_{g_\varepsilon}^{\mathrm{nat}}(s+u;a,a)
\notag\\
 &=\int_0^\infty te^{tE}
                 K_{g_\varepsilon}^{\mathrm{nat}}(t;a,a)\,dt
 =-\Phi_{g_\varepsilon}'(E).
\label{eq:norm-semigroup}
\end{align}
The factor $t$ makes this integral finite on a surface. Unlike
the unrenormalized diagonal Green function, the norm does not
require its own subtraction. Transport is unitary, proving
(\ref{eq:source-norm}).

Retain the source factor
\begin{equation}
\rho_\varepsilon(a)^{-1/2}
=1-\frac{\varepsilon}4q(a)
 +\varepsilon^2\left(\frac{q(a)^2}{32}+\frac{r(a)}8\right)
 +O(\varepsilon^3).
\label{eq:source-factor}
\end{equation}
Its product with the moving-energy column gives
\begin{align}
U_0&=F_0,\notag\\
U_1&=F_1-\frac14q(a)F_0,\notag\\
U_2&=F_2-\frac14q(a)F_1
            +\left(\frac{q(a)^2}{32}+\frac{r(a)}8\right)F_0.
\label{eq:U012}
\end{align}
Consequently
$S_0=\|U_0\|^2$,
$S_1=2\operatorname{Re}\langle U_0,U_1\rangle$, and
$S_2=\|U_1\|^2+2\operatorname{Re}\langle U_0,U_2\rangle$.
For $N_\varepsilon=N_0+\varepsilon N_1+\varepsilon^2N_2$,
the equations from $N_\varepsilon^2S_\varepsilon=1$ are
\begin{align}
N_0^2S_0&=1,\notag\\
2N_0N_1S_0+N_0^2S_1&=0,\notag\\
(N_1^2+2N_0N_2)S_0+2N_0N_1S_1+N_0^2S_2&=0.
\label{eq:N-equations}
\end{align}
They give
\begin{equation}
N_0=S_0^{-1/2},\quad
N_1=-N_0\frac{S_1}{2S_0},\quad
N_2=N_0\left(\frac{3S_1^2}{8S_0^2}
                         -\frac{S_2}{2S_0}\right).
\label{eq:N-solutions}
\end{equation}
In particular the $N_1^2$ term has been kept.
Since
\begin{align}
S_1&=Q_1-\frac12q(a)Q_0,\notag\\
S_2&=Q_2-\frac12q(a)Q_1
           +\left(\frac{q(a)^2}8+\frac{r(a)}4\right)Q_0,
\label{eq:S-Q}
\end{align}
one obtains $N_\varepsilon\rho_\varepsilon(a)^{-1/2}
=Q_\varepsilon^{-1/2}$, consistently with the exact positive
scalar cancellation in (\ref{eq:normalized-column}).
As a separate check, expanding the right-hand side of
(\ref{eq:norm-semigroup}) at the moving energy gives
\begin{align}
S_0&=-D,\notag\\
S_1&=-\Phi_1'[h](E_0)-E_1\Phi_0''(E_0),\notag\\
S_2&=-\Phi_2'[h,h](E_0)-E_1\Phi_1''[h](E_0)
        -E_2\Phi_0''(E_0)-\frac12E_1^2\Phi_0'''(E_0).
\label{eq:S-Phi}
\end{align}

For completeness, full substitution of (\ref{eq:F}) into the
second normalized coefficient yields
\begin{align}
\psi_2[h,h](X)=\frac1{\sqrt{Q_0}}\bigg[
&G_2[h,h](E_0;X,a)
 +E_1[h]G_1'[h](E_0;X,a)\notag\\
&+E_2[h,h]G_0'(E_0;X,a)
 +\frac12E_1[h]^2G_0''(E_0;X,a)\notag\\
&-\frac{Q_1[h]}{2Q_0}
    \left(G_1[h](E_0;X,a)+E_1[h]G_0'(E_0;X,a)\right)\notag\\
&+\left(\frac{3Q_1[h]^2}{8Q_0^2}
              -\frac{Q_2[h,h]}{2Q_0}\right)G_0(E_0;X,a)
\bigg].
\label{eq:psi2-full}
\end{align}
To check its norm directly, put
$A=Q_1/(2Q_0)$,
$B=3Q_1^2/(8Q_0^2)-Q_2/(2Q_0)$.
The first coefficient gives $Q_1-2AQ_0=0$, and the
second gives
\begin{equation}
Q_0\left(\|\psi_1\|_g^2+
     2\operatorname{Re}\langle\psi_0,\psi_2\rangle_g\right)
=Q_2-2AQ_1+(A^2+2B)Q_0=0.
\label{eq:scalar-norm-check}
\end{equation}
This is independent of the tensor-kernel cancellation
(\ref{eq:W-norm})--(\ref{eq:Z-norm}).

\section{Gaussian contractions and the finite-mode check}
\label{app:numerical}

For a smooth real test tensor $J^{ij}$, the characteristic
functional of (\ref{eq:KL}) is
\begin{equation}
\mathbb E\exp\left(i\int_MJ^{ij}h_{ij}d\mu_g\right)
=\exp\left[-\frac12\sum_Ac_A
 \left(\int_MJ^{ij}(e_A)_{ij}d\mu_g\right)^2\right].
\label{eq:characteristic}
\end{equation}
Its first derivative at zero gives zero mean and its second
derivative gives (\ref{eq:KL}); evenness gives vanishing odd
moments. More explicitly, for a finite truncation,
\begin{equation}
\mathbb E B[h_N,h_N]
=\sum_{A,B\leq N}\sqrt{c_Ac_B}\,
      B[e_A,e_B]\mathbb E[\xi_A\xi_B]
=\sum_{A\leq N}c_AB[e_A,e_A].
\label{eq:finite-contraction}
\end{equation}
The summability estimate \eqref{eq:convergence}, together with the
continuity bounds \eqref{eq:deterministic-continuity} proved in
Appendix~\ref{app:response-continuity}, gives convergence of the
infinite-dimensional Taylor-coefficient contractions.
For complex responses, the first factor is conjugated in a
norm square.

In the flat-torus cutoff of Section \ref{sec:conditions},
orthonormal fibre matrices are
\begin{equation}
B^{\mathrm{tr}}=\frac1{\sqrt2}
 \begin{pmatrix}1&0\\0&1\end{pmatrix},\quad
B^1=\frac1{\sqrt2}\begin{pmatrix}1&0\\0&-1\end{pmatrix},\quad
B^2=\frac1{\sqrt2}\begin{pmatrix}0&1\\1&0\end{pmatrix}.
\label{eq:fibre-basis}
\end{equation}
Their spectral weights are respectively $2(1+\alpha),2,2$.
In the independent component basis
$E_{11}$, $E_{22}$, and $E_{12}+E_{21}$, the covariance of the three
component amplitudes, for each normalized scalar mode, is its
scalar spectral weight times
\begin{equation}
\sigma^2
\begin{pmatrix}
2+\alpha&\alpha&0\\
\alpha&2+\alpha&0\\
0&0&1
\end{pmatrix}.
\label{eq:component-covariance}
\end{equation}
The different off-diagonal entry from the orthonormal basis is
a basis normalization, not a missing factor of two.

Let $\varphi_n(X)=e^{in\cdot X}/(2\pi)$ for the nine free trial
modes and $v_n=\overline{\varphi_n(a)}$. The finite
principal-function analogue used in the check is
\begin{equation}
\Phi_\varepsilon^N(E)=\frac1{\alpha_R}
+\rho_\varepsilon(a)^{-1}v^*
 \left[(H_\varepsilon^N-E_R)^{-1}
                      -(H_\varepsilon^N-E)^{-1}\right]v .
\label{eq:finite-principal}
\end{equation}
Its coupling is chosen so that $E_0$ is its unperturbed zero.
The smooth metric responses of $H_\varepsilon^N$ are obtained
from the transported differential forms on the quadrature
grid. Both bases are evaluated separately; mixed quadratic
coefficients follow from
\begin{equation}
B[u,v]=\frac12\{B[u+v,u+v]-B[u,u]-B[v,v]\}.
\label{eq:polarization}
\end{equation}
The comparison tests the mode sum against a component-covariance
contraction of the independently evaluated responses. The values
in (\ref{eq:numerical-values}) are for this cutoff model.
They do not estimate the continuum mean energy or prove cutoff
independence.

The linear and quadratic coefficient equations, the scalar source
cancellation, and the normalization identities are algebraic
checks independent of this discretization. The Fourier calculation
tests their implementation on nonconstant fields and the covariance
contraction at finite dimension; it supplies no unproved
functional-analytic limit.

\section{Derivation of the Renormalized Principal Function}
\label{app:principal-subtraction}

For a single point interaction the formal principal function is
$\Phi_g(E)=1/\alpha-G_0(E;a,a)$, where $1/\alpha$ denotes the bare
inverse coupling, unrelated to the covariance parameter in
(\ref{eq:C}). The difficulty is the coincident free Green function.
Indeed, the formal spectral expression
$\sum_n|\phi_n(a)|^2/(E_{g,n}-E)$ is the heat integral in
(\ref{eq:free-kernel}) evaluated at equal endpoints. For
$E<\inf\operatorname{spec}H_0$, introduce a lower heat-time cutoff
$\eta>0$. Since $K_0(t;a,a)=\sum_n e^{-tE_{g,n}}|\phi_n(a)|^2$,
integration of nonnegative terms gives
\[
 G_{0,\eta}(E;a,a):=\int_\eta^\infty e^{tE}K_0(t;a,a)\,dt
 =\sum_n|\phi_n(a)|^2
       \frac{e^{-\eta(E_{g,n}-E)}}{E_{g,n}-E}.
\]
On a smooth surface $K_0(t;a,a)=(4\pi t)^{-1}+O(1)$ as
$t\downarrow0$, also for the fixed smooth potential $U$. Thus
$G_{0,\eta}(E;a,a)=(4\pi)^{-1}\log(1/\eta)+O(1)$: the divergent
term is independent of $E$.

Fix $E_R=-\mu_R^2<\inf\operatorname{spec}H_0$. Prescribing the value
$1/\alpha_R$ of the principal function at $E_R$ fixes the cutoff
inverse coupling by $1/\alpha_\eta=1/\alpha_R+G_{0,\eta}(E_R;a,a)$.
With the \emph{same} cutoff at both energies this gives
\[
 \frac{1}{\alpha_\eta}-G_{0,\eta}(E;a,a)
 =\frac{1}{\alpha_R}
   +\int_\eta^\infty (e^{tE_R}-e^{tE})K_0(t;a,a)\,dt .
\]
The integrand is $(E_R-E)/(4\pi)+O(t)$ at zero. For $t\geq1$ the
spectral expansion bounds $K_0(t;a,a)$ by
$e^{-(t-1)\inf\operatorname{spec}H_0}K_0(1;a,a)$, so both energies
are separated from the large-time growth rate. Taking $\eta\downarrow0$
gives
\[
 \boxed{\displaystyle
 \Phi_g(E)=\frac1{\alpha_R}
    +\int_0^\infty(e^{tE_R}-e^{tE})K_0(t;a,a)\,dt .}
\]
For real energies below the spectrum, $e^{tE_R}-e^{tE}$ has constant
sign. Integrating its absolute value against the nonnegative heat
series therefore justifies termwise integration of the \emph{difference}
and proves absolute convergence of
\begin{equation}
 \begin{aligned}
 \Phi_g(E)
 &=\frac1{\alpha_R}+\sum_n|\phi_n(a)|^2
       \left(\frac1{E_{g,n}-E_R}-\frac1{E_{g,n}-E}\right)\\
 &=\frac1{\alpha_R}
   +(E_R-E)\sum_n
     \frac{|\phi_n(a)|^2}{(E_{g,n}-E_R)(E_{g,n}-E)} .
 \end{aligned}
 \label{eq:subtracted-principal-spectral}
\end{equation}
No separate unregularized diagonal is assigned a value. In a metric
variation we keep $E_R$ and $1/\alpha_R$ fixed, so the same
renormalization condition $\Phi_{g_\varepsilon}(E_R)=1/\alpha_R$
specifies the interaction for every nearby metric. It is the cutoff
counterterm, through the heat kernel at $a$, that changes with the
metric.

\section{Flat-Torus Factorization of the Tensor Covariance}
\label{app:flat-covariance}

On $T^2=\mathbb R^2/(L_1\mathbb Z\times L_2\mathbb Z)$ with its
Euclidean metric, the coordinate orthonormal frame descends under
translations to a global parallel frame. Thus for any constant
symmetric polarization $B$, $\mathscr L(fB)=(-\Delta_g f)B$.
All three fibre polarizations have the same scalar spectral factor.
In the complex Fourier basis the first line of (\ref{eq:C-sectors})
is equivalently
\[
 C_p(x,y)=\frac1{\mathcal V}\sum_{n\in\mathbb Z^2}
 \frac{e^{\,i k_n\cdot(x-y)}}{(|k_n|^2+\mu_{\mathrm{cov}}^2)^p},
 \qquad \mathcal V=L_1L_2,\quad
 k_n=(2\pi n_1/L_1,2\pi n_2/L_2).
\]
Here the normalized Fourier mode at $x$ is multiplied by its complex
conjugate at $y$. In the parallel frame the remaining factor acts only
on the fibre. With all indices lowered, the projectors in
(\ref{eq:projections}) have kernels
\[
 (P_{\rm tr})_{ij,kl}=\tfrac12 g_{ij}g_{kl},\qquad
 (P_{\rm tf})_{ij,kl}
 =\tfrac12(g_{ik}g_{jl}+g_{il}g_{jk})-\tfrac12g_{ij}g_{kl}.
\]
In each kernel the indices $k,l$ contract against a test tensor
with its indices raised, leaving $i,j$ as the output indices. Thus
\[
 \begin{aligned}
 \bigl[2P_{\rm tf}+2(1+\alpha)P_{\rm tr}\bigr]_{ij,kl}
 &=g_{ik}g_{jl}+g_{il}g_{jk}-g_{ij}g_{kl}
       +(1+\alpha)g_{ij}g_{kl}\\
 &=g_{ik}g_{jl}+g_{il}g_{jk}+\alpha g_{ij}g_{kl}.
 \end{aligned}
\]
Multiplication by $\sigma^2 C_p(x,y)$ gives (\ref{eq:C-flat}).
On a curved surface $g$ is still parallel, but the traceless
polarizations need not be globally parallel. Their rough Laplacian
has its own spectral kernel, and identification of different fibres
by parallel transport can depend on the path. The tensor sum
(\ref{eq:C-sectors}) does not require such an identification.

\section{Sobolev Continuity and Proof of the Diagonal Heat-Variation Bounds}
\label{app:response-continuity}

On a fixed smooth compact surface without boundary the Gaussian
curvature has a finite minimum $\kappa$, so $\Ric_g\geq\kappa g$.
Each $\nabla_g^m\operatorname{Rm}_g$ is continuous and bounded,
and the background has positive injectivity radius by compactness.
There is no sign restriction on the curvature. Constants may depend
on this surface and the fixed smooth real potential $U$; they are
not uniform over all compact surfaces. Only the background is
assumed smooth. We use its Sobolev norms throughout, with negative
spaces defined by duality relative to $d\mu_g$.

\paragraph{Theorem (continuity of the deterministic responses).}
Under \eqref{eq:chosen-zero}, with $I,E_R$ as in
Section~\ref{sec:conditions}, all four estimates
\eqref{eq:deterministic-continuity} hold. The last two also hold
in $C(K)$ for each $K\Subset M\setminus\{a\}$, with constants
depending on $K$. The principal function and transported free
column are real analytic in a neighborhood of the background
and the indicated energies, the latter in $L^2_g:=L^2(M,d\mu_g)$ and $C(K)$.
The moving energy and normalized state in the phase of
\eqref{eq:normalized-column} are real analytic near the background.
The neighborhood for the branch may depend on the chosen zero
and source. We first prove these assertions by resolvents, then
identify the responses with the heat integrals.

\paragraph{Common domain and subtracted resolvent.}
Write $g_k=g+k$, $k\in\B$. On a sufficiently small real ball,
$g/2\leq g_k\leq 3g/2$ by $H^6\hookrightarrow C^{4,\eta}$,
$0<\eta<1$. In the complexified $H^6$ algebra, inversion and
the logarithm at the identity are given by convergent power series.
Thus the coefficients of orders two, one and zero in
\eqref{eq:exact-transport} are holomorphic in $H^6,H^5,H^4$,
respectively, all embedded in $L^\infty$. In particular
$\widetilde H(k)=J_k H_0[g_k]J_k^{-1}$ extends holomorphically
as a map $H^2\to L^2_g$ with
$\|\widetilde H(k)-H_0\|_{H^2\to L^2}\le C\|k\|_\B$.
The graph estimate \eqref{eq:heat-graph-small} below gives the
common closed domain $H^2$ and the real form realization.
At zero its derivative $A_u=V^{(1)}[u]$ and half-Hessian
$B_{uv}=V^{(2)}[u,v]$ have norms bounded by $C\|u\|_\B$ and
$C\|u\|_\B\|v\|_\B$. Integration by parts gives symmetry for the
bilinear pairing $\int fg\,d\mu_g$, also after complexification.
Transposition therefore gives the same bounds $L^2_g\to H^{-2}$
and preserves holomorphy; no complex conjugate of $k$ is taken.

Let $I_*$ be the closed interval spanned by $I$ and $E_R$.
On a small complex neighborhood of $I_*$ the spectral gap and
the graph estimate $\|w\|_{H^2}\leq C(\|H_0w\|_g+\|w\|_g)$
give $\|R_0(E)\|_{L^2\to H^2}\leq C_I$.
After shrinking the metric ball,
$\|(\widetilde H(k)-H_0)R_0(E)\|_{2\to2}<1/2$ uniformly.
The resulting Neumann series and its bilinear transpose give
the compatible, jointly holomorphic mappings
\[
 R_k(E)=(\widetilde H(k)-E)^{-1}:
 \quad L^2_g\longrightarrow H^2,\qquad H^{-2}\longrightarrow L^2_g .
\]
Compatibility follows from symmetry on $L^2_g$ in the bilinear
pairing. In particular the second map inverts
$\widetilde H(k)-E:L^2_g\to H^{-2}$ by transposition.
Since $H^2\hookrightarrow C^0$, $\delta_a\in H^{-2}$ uniformly
in $a$ and $f_{k,E}=R_k(E)\delta_a$ is an analytic $L^2_g$ column.
Writing $R=R_0(E)$ and $f=f_{0,E}$, its fixed-energy coefficients are
\[
 G_1[u]=-RA_u f,\qquad
 G_2[u,v]=\tfrac12R(A_uRA_v+A_vRA_u)f-RB_{uv}f .
\]
Every insertion takes $L^2$ to $H^{-2}$, and the next resolvent
returns it to $L^2$; no second-order operator is applied as an
$L^2$ operator to the singular column.

The identity $R_k(E_R)-R_k(E)=(E_R-E)R_k(E_R)R_k(E)$ permits
pairing the difference with $\delta_a$ at both ends: the product
maps $H^{-2}$ into $H^2$. Changing its diagonal back to the natural
measure supplies $\rho_k(a)^{-1}$. For real $k,E$ this gives
\[
 \Phi_{g_k}(E)=\frac1{\alpha_R}
 +(E_R-E)\rho_k(a)^{-1}\langle f_{k,E_R},f_{k,E}\rangle_g .
\]
Here the inner product is conjugate-linear in its first argument;
both columns are real. For real parameters the spectral expansion
of the product gives the paired difference in
\eqref{eq:subtracted-principal-spectral} for $g_k$. Indeed, for
each eigenvalue $\lambda$ the multiplier is
$(E_R-E)/[(\lambda-E_R)(\lambda-E)]$. The series is absolutely
convergent by Cauchy--Schwarz for the two columns. The identification
with the heat definition, including its cutoff, is detailed below.

For complex parameters use the bilinear extension of this real
pairing. The inverse density is bounded and holomorphic, and so
are the two columns on a smaller ball. In the half-Hessian of
their pairing the product of first variations contributes
\[
 \tfrac12\big\{\langle G_1[u](E_R),G_1[v](E)\rangle_g+
                 \langle G_1[v](E_R),G_1[u](E)\rangle_g\big\}
\]
on real directions, in addition to the two quadratic column terms.
The same product rule applies to $\rho_k(a)^{-1}$.
Cauchy's inequalities on smaller metric and energy discs now give
the first two rows of \eqref{eq:deterministic-continuity}, uniformly
on $I$, including $\Phi_1'$. Equivalently,
$\partial_E R_k(E)=R_k(E)^2$; all required energy derivatives of
the columns are bounded on the same compact interval.

\paragraph{Following the zero and normalizing the column.}
Since $D=-\|f_{0,E_0}\|_g^2\ne0$, the implicit-function theorem
gives a local real-analytic zero $E(k)$ still below the free
spectrum. Indeed, fix $\max I_*<c<\inf\operatorname{spec}H_0$.
The form of $H_0-c$ controls $\|w\|_{H^1}^2$: the gap controls
$\|w\|_g^2$ and $U-c$ is bounded. By integration by parts in
\eqref{eq:exact-transport} the form perturbation on $w$ is at
most $C\|k\|_\B\|w\|_{H^1}^2$ in absolute value. Thus $c$ stays
below the free spectrum, and $E(k)<c$ by continuity.
Equations \eqref{eq:E1}--\eqref{eq:E2} and the scalar bounds
give $|E_1[u]|\le C\|u\|_\B$ and
$|E_2[u,v]|\le C\|u\|_\B\|v\|_\B$ by symmetric polarization.

The transported column $F(k)=f_{k,E(k)}$ has the coefficients
\eqref{eq:F}. In particular, with all free columns evaluated at $E_0$,
\[
 \begin{aligned}
 F_2[u,v]={}&G_2[u,v]+\tfrac12\big(E_1[u]G_1'[v]+E_1[v]G_1'[u]\big)\\
 &+E_2[u,v]G_0'+\tfrac12 E_1[u]E_1[v]G_0'' .
 \end{aligned}
\]
Each term is bounded in $L^2_g$ by $C\|u\|_\B\|v\|_\B$;
$F_1[u]=G_1[u]+E_1[u]G_0'$ has the linear bound.
For $Q(k)=\|F(k)\|_g^2$, continuity gives $Q(k)>Q_0/2$ locally.
By \eqref{eq:Q},
\[
 \begin{aligned}
 |Q_1[u]|&\le 2\|F_0\|_g\|F_1[u]\|_g,\\
 Q_2[u,v]&=\operatorname{Re}\langle F_1[u],F_1[v]\rangle_g
          +2\operatorname{Re}\langle F_0,F_2[u,v]\rangle_g .
 \end{aligned}
\]
The positive source factor $\rho_k(a)^{-1/2}$ cancels in the
normalized state. Hence it is the real-analytic map $F(k)Q(k)^{-1/2}$.
In \eqref{eq:psi-coefficients} the terms added to $F_2[u,v]$
inside the quadratic bracket are
\[
 -\frac{Q_1[u]F_1[v]+Q_1[v]F_1[u]}{4Q_0}
 +\left(\frac{3Q_1[u]Q_1[v]}{8Q_0^2}-\frac{Q_2[u,v]}{2Q_0}\right)F_0 .
\]
Cauchy--Schwarz bounds each by $C\|u\|_\B\|v\|_\B$; the linear
bracket is bounded by $C\|u\|_\B$. This proves the last two rows
of \eqref{eq:deterministic-continuity}.

\paragraph{Evaluation off the source.}
For $K\Subset M\setminus\{a\}$ take smooth cutoffs supported
away from $a$, with $\chi_0=1$ near $K$ and $\chi_1=1$ near
$\operatorname{supp}\chi_0$. We also have
$R_k(E):H^{-1}\to H^1$ analytically: in the form scale of
$L=H_0+b\ge1$ introduced below, the background norm is controlled
by $\sup_{\lambda\in\operatorname{spec}H_0}
(\lambda+b)/|\lambda-E|$. The form norm is equivalent to $H^1$;
the preceding form perturbation estimate, in its bilinear version,
gives the Neumann series on this scale. The inverses agree by
uniqueness in $L^2_g\to H^{-2}$. Put $C_i=[\widetilde H(k),\chi_i]$.
The product rule gives
$C_i f=-2g_k^{jl}(\nabla_j\chi_i)\nabla_l f
       -\nabla_j(g_k^{jl}\nabla_l\chi_i)f$.
These operators are bounded and analytic $H^1\to L^2_g$ and,
by transposition, $L^2_g\to H^{-1}$. For $f=f_{k,E}$ the
distributional equation and $\chi_i\delta_a=0$ give
\[
 \chi_1 f=R_k(E) C_1 f\in H^1,\qquad
 \chi_0 f=R_k(E) C_0(\chi_1 f)\in H^2 .
\]
Consequently the column depends analytically on $(k,E)$ in
$C(K)$ by $H^2\hookrightarrow C^0$. Composition with $E(k)$ and
the same scalar normalization prove both local bounds, with no
evaluation at the pole. This completes the resolvent proof
independently of \eqref{eq:heat-hypothesis}.

\paragraph{Theorem (uniform first and second natural heat variations).}
For $\mathsf B=H^6(M,S^2T^*M;\mathbb R)$ there exist $r,C>0$ such
that for every real $k$ with $\|k\|_{\mathsf B}\leq r$, every
$a\in M$, $0<t\leq1$ and $u,v\in\mathsf B$,
\[
 \left|D_kK^{\mathrm{nat}}_{g+k}(t;a,a)[u]\right|
 \leq Ct^{-1}\|u\|_{\mathsf B},\qquad
 \left|\frac12D_k^2K^{\mathrm{nat}}_{g+k}(t;a,a)[u,v]\right|
 \leq Ct^{-1}\|u\|_{\mathsf B}\|v\|_{\mathsf B}.
\]
At $k=0$ these are precisely the two bounds of
(\ref{eq:heat-hypothesis}) with the convention
$\kappa_2=\frac12D_k^2K^{\mathrm{nat}}_{g+k}|_{k=0}$.
The proof uses the background Gaussian heat estimates
\cite{saloffcoste1992,davies1989}, the analytic-semigroup
method \cite{kato1995,henry1981}, and the following explicit
operator and kernel estimates. It does not differentiate an
ordinary pointwise Gaussian heat-kernel inequality.

\paragraph{Background heat kernel and point evaluation.}
Saloff-Coste \cite[Theorem~6.1]{saloffcoste1992} gives a Gaussian upper bound for the heat kernel of a divergence-form operator, measured using small-ball volumes. Apply it only to the ordinary Laplacian of the fixed real metric, with \(x=y\), on the component of \(x\). Compactness gives uniform coordinate balls with \(\vol_g B(x,\sqrt{s})\ge c_gs\) for small \(s\); the Ricci term is bounded because \(\Ric_g\ge-\max(0,-\kappa)g\). For times bounded away from zero, compactness and continuity of the heat kernel suffice. Thus \(K_g^\Delta(s;x,x)\le C_g/s\) for \(0<s\le1\). Theorems 6.3 and 6.5 of Saloff-Coste \cite{saloffcoste1992} bound time derivatives and spatial/time derivatives, respectively; neither is a theorem about metric derivatives.

Choose \(b=1+\|U_-\|_\infty\), where \(U_-=\max(-U,0)\), and let \(L=-\Delta_g+U+b\ge1\). Real heat-kernel domination gives \(0\le K_L(s;x,x)\le e^{-s}K_g^\Delta(s;x,x)\) since \(U+b\ge1\) (apply the real Feynman--Kac formula with this pointwise bound on the weight). For \(s\ge1\), the Laplacian diagonal is nonincreasing in \(s\) by its nonnegative spectral expansion. Hence
\[
 K_L(s;x,x)\le e^{-s}K_g^\Delta(s;x,x)
 \le e^{-s}K_g^\Delta(1;x,x)\le C_g e^{-s}\le \frac{C_g}{s},
 \qquad s\ge1 ,
\]
where the last inequality uses \(e^{-s}\le s^{-1}\).
Together with the small-time estimate, this gives \(K_L(s;x,x)\le C/s\)
for every \(s>0\), with a background-dependent constant.

For an orthonormal eigenbasis \(L\phi_j=\lambda_j\phi_j\), use Tonelli's theorem on nonnegative terms:
\[
 \sum_j\frac{|\phi_j(x)|^2}{(1+t\lambda_j)^2}
  =\int_0^\infty v e^{-v}K_L(vt;x,x)\dd v\le C/t.
\]
Cauchy--Schwarz on finite spectral sums, then graph-norm density in \(D(L)=H^2(M)\) and \(H^2\hookrightarrow C^0\), give the scaled evaluation estimate
\begin{equation}
 |f(x)|\le C t^{-1/2}\norm{(1+tL)f}_2.                              \label{eq:heat-evaluation-scaled}
\end{equation}

\paragraph{Holomorphic transported semigroup.}
On the complex ball $\|k\|_\B<R$ used above, write
\[
 a_k=(g+k)^{-1},\qquad \rho_k=(\det(I+g^{-1}k))^{1/2},\qquad
 s_k=\tfrac12\log\rho_k=\tfrac14\Tr\log(I+g^{-1}k).
\]
The inverse, log and exponential power series converge in the complex \(H^6\) algebra for small \(R\) (matrix multiplication uses finitely many scalar products). The branches are the ones at \(k=0\); in particular \(\sup_{k,x}|\rho_k(x)^{-1}|<\infty\). On real metrics \(J_k=e^{s_k}\) is the unitary map to \(L^2_g\). Conjugating the divergence-form expression for the Laplacian yields
\begin{align*}
 L_k f&=J_k(-\Delta_{g+k}+U+b)J_k^{-1}f\\
 &=-\nabla_i(a_k^{ij}\nabla_j f)+
 \big[U+b+\nabla_i(a_k^{ij}\nabla_js_k)
                 +a_k^{ij}\nabla_i s_k\nabla_j s_k\big]f .
\end{align*}
Only the two additional drift terms from the density transport
cancel; the principal divergence remains. The last line defines
the complex family. The coefficient bounds above give the first
estimate below:
\begin{equation}
 \norm{(L_k-L)f}_2\le C\norm{k}_{\B}\norm{f}_{H^2},
 \qquad \norm{f}_{H^2}\le C_g'\norm{Lf}_2.                           \label{eq:heat-graph-small}
\end{equation}
For the second estimate use $\|f\|_2\le\|Lf\|_2$,
$\|\nabla f\|_2^2\le\langle f,Lf\rangle_g$ and
$\Delta_g f=(U+b)f-Lf$. The integrated Bochner identity bounds
$\|\nabla^2 f\|_2^2$ by
$\|\Delta_g f\|_2^2+\max(0,-\kappa)\|\nabla f\|_2^2$.
Truncating the smooth spectral resolution proves $D(L)\subset H^2$;
smooth approximation in $H^2$ and closedness give the converse.
For small $R$ the relative bound in \eqref{eq:heat-graph-small} is
less than one, so the two graph norms are equivalent and $L_k$
is closed on $H^2$.

Fix $0<\theta<\pi/2$. For $|\arg z|\ge\theta$ and $\lambda\ge1$,
$|z-\lambda|\ge\sin(\theta/2)(|z|+\lambda)$. Thus
$\mathcal R(z)=(L-z)^{-1}$ satisfies
$(1+|z|)\|\mathcal R(z)\|+\|L\mathcal R(z)\|\le C_\theta$.
Shrink $R$ so that $\|(L_k-L)\mathcal R(z)\|\le1/2$. Factoring
$L_k-z$ on $H^2$ gives the holomorphic inverse
\[
 \mathcal R_k(z)=(L_k-z)^{-1}
 =\mathcal R(z)[I+(L_k-L)\mathcal R(z)]^{-1}
\]
with the same bounds up to a factor two. In particular
$L_k-z:H^2\to L^2_g$ is bijective, and its inverse has range $H^2$.
For real $k$, $J_k^{\pm1}$ preserve $H^1$ and $H^2$. Integration
by parts identifies the form on $H^2$ with the transported natural
form, coercive on $H^1$ since $U+b\ge1$ and the metric is uniformly
elliptic. At $z=-1$ the inverse just constructed solves the weak
equation for every $L^2_g$ datum. Uniqueness identifies it with
the form resolvent, hence $L_k$ is the self-adjoint realization.

For $t>0$ define $T_k(t)$ by integration of
$e^{-tz}(z-L_k)^{-1}/(2\pi i)$, with $(z-L_k)^{-1}=-\mathcal R_k(z)$.
Follow the upper ray $\arg z=\theta$ inward to radius $1/t$,
then the arc with argument increasing from $\theta$ to $2\pi-\theta$
through the negative axis, and the lower ray outward. For each fixed $\lambda\ge1$, close the scalar contour on the
right and let the outer radius tend to infinity. The closing arc decays exponentially;
the positive orientation gives $e^{-t\lambda}$ by residues.
The spectral theorem therefore gives $T_k(t)=e^{-tL_k}$ for real
$k$. On the left arc $|e^{-tz}|\le e$ and its length is at most
$2\pi/t$. On the rays the two norm bounds reduce, respectively, to
\[
 C\int_{1/t}^{\infty}\frac{e^{-tq\cos\theta}}{1+q}\,dq,\qquad
 C\int_{1/t}^{\infty}e^{-tq\cos\theta}\,dq .
\]
The arc obeys the same orders, so substitution of $tq$ gives
\begin{equation}
 \norm{T_k(t)}_{2\to2}+t\norm{LT_k(t)}_{2\to2}\le C_\theta,
 \qquad 0<t\le1.                                                       \label{eq:heat-sectorial-smoothing}
\end{equation}
For fixed $t>0$ convergence is normal in
$\mathcal L(L^2_g,H^2)$ by \eqref{eq:heat-graph-small}.
The semigroup law and bilinear transpose symmetry on $L^2_g$
continue to the complex ball: a holomorphic difference vanishing
on the real ball has all Taylor coefficients zero there by real
polarization and complex linearity. No positivity is used at
complex parameters.

\paragraph{Natural diagonal and Cauchy estimates.}
For \(k\) complex, define the row \(l_{k,a}\in L^2_g\) by the \emph{bilinear} pairing
\[
 (T_k(t/2)f)(a)=\int_M l_{k,a}(x)f(x)\dd\mu_g(x).
\]
This identifies bounded linear functionals on complex \(L^2\) with \(L^2\) by a linear isometry. Thus \(l_{k,a}\) is holomorphic in \(k\), and \eqref{eq:heat-evaluation-scaled}--\eqref{eq:heat-sectorial-smoothing} give \(\|l_{k,a}\|_2\le Ct^{-1/2}\). For real \(k\), the transported symmetric real heat kernel at time \(t\) has diagonal \(\int_M l_{k,a}^2\dd\mu_g\) by the semigroup law. This is a pointwise identity: the positive-time map takes values in \(H^2\hookrightarrow C^{0,\gamma}\), \(0<\gamma<1\), so its rows vary continuously in \(a\) in \(L^2\) and their pairings give a continuous kernel.

The two endpoint transport factors have product \(\rho_k(a)\). Thus the scalar
\begin{equation}
 \mathcal K_t(k)=e^{bt}\rho_k(a)^{-1}\int_M l_{k,a}(x)^2\dd\mu_g(x)
                                                                         \label{eq:heat-diagonal-holomorphic}
\end{equation}
equals the \emph{unshifted natural} diagonal \(K_t(k)\) on real metrics. The square, rather than a squared modulus, is essential for its holomorphic extension. Uniformly on the complex ball,
\[
 |\mathcal K_t(k)|\le e^b\sup_{k,a}|\rho_k(a)^{-1}|\;\norm{l_{k,a}}_2^2
                    \le C t^{-1}.
\]
Let \(d=R/4\) and \(\|k_0\|\le R/4\). For unit directions \(u,v\), the bidisc \(k_0+z u+w v\), \(|z|,|w|\le d\), stays in the ball. One-variable and mixed two-variable Cauchy estimates give
\[
 |DK_t(k_0)[u]|\le Ct^{-1}/d,\qquad
 |\tfrac12 D^2K_t(k_0)[u,v]|\le Ct^{-1}/(2d^2).
\]
Scaling the directions proves (\ref{eq:heat-hypothesis}). These are Fr\'echet derivatives because the operator series, the normally convergent contour, and the continuous bilinear pairing in \eqref{eq:heat-diagonal-holomorphic} are holomorphic maps on the Banach ball.

\textbf{The article's density convention.} For \(k=\varepsilon h\), put \(q=\Tr_g h\), \(r_h=\Tr((g^{-1}h)^2)\). Expanding the log determinant gives
\[
 \rho_{\varepsilon h}(a)^{-1}=1-\tfrac12\varepsilon q(a)
     +\varepsilon^2\big(\tfrac18q(a)^2+\tfrac14r_h(a)\big)+O(\varepsilon^3).
\]
If \(\widetilde K_0,\widetilde K_1,\widetilde K_2\) are the unshifted transported diagonal Taylor coefficients, \eqref{eq:heat-diagonal-holomorphic} therefore gives exactly
\begin{align*}
 \kappa_1[h]&=\widetilde K_1[h]-\tfrac12q(a)\widetilde K_0,\\
 \kappa_2[h,h]&=\widetilde K_2[h,h]-\tfrac12q(a)\widetilde K_1[h]
                 +\big(\tfrac18q(a)^2+\tfrac14r_h(a)\big)\widetilde K_0.
\end{align*}
Polarization yields \(\kappa_2[u,v]=\tfrac12D^2K_t(0)[u,v]\) also when \(u\ne v\). In particular the bound is for the complete coefficients in (\ref{eq:kappa}), not for a kernel differentiated at fixed volume by mistake.

\paragraph{Identification with the Duhamel coefficients.}
It remains to identify the transported coefficients just differentiated with those defined by (\ref{eq:Duhamel}). This step is at fixed positive \(t\); it need not produce its own uniform bound as \(t\downarrow0\).

Here $T=T_0$ denotes the shifted background heat operator. Expansion
of the transported expression in Section~\ref{sec:metric} gives
$A_u=DL_0[u]$ and $B_{uv}=\tfrac12 D^2L_0[u,v]$ as above.
For a real direction $h$ put $P_\varepsilon=L_{\varepsilon h}-L$.
For smooth $f$, $T(s)f$ stays in the common domain; differentiating
$T_{\varepsilon h}(t-s)T(s)f$ in $s$ and integrating gives
\[
 T_{\varepsilon h}(t)f-T(t)f
 =-\int_0^t T_{\varepsilon h}(t-s)P_\varepsilon T(s)f\dd s .
\]
For $m=0,2,4$, the coefficients of orders two, one and zero in
Section~\ref{sec:metric} vary analytically in $H^6,H^5,H^4$.
Since $H^2,H^4$ are multiplication algebras and the coefficients
are bounded, $P_\varepsilon:H^{m+2}\to H^m$ has norm at most
$C|\varepsilon|\|h\|_\B$, with its power series on each scale.

For clarity, $\|L^j f\|_2$ is equivalent to $\|f\|_{H^{2j}}$
for $0\le j\le3$ on the smooth background. In fact for a smooth
tensor $w$, integration by parts twice, commuting the rough
Laplacian past $\nabla$, gives
\[
 \|\nabla^2 w\|_2^2\le
 \|\nabla^*\nabla w\|_2^2+C_g\|w\|_{H^1}^2 .
\]
The commutator consists of contractions of curvature with $\nabla w$
and its first derivative with $w$. Apply this estimate to
$w=\nabla^m f$. Commuting the $m$ derivatives past the Laplacian
leaves derivatives of $f$ of order at most $m$ with smooth bounded
coefficients, as does the product rule on $Uf$. Absorb the
intermediate order using
$\|\nabla w\|_2^2\le\sqrt{2}\|w\|_2\|\nabla^2w\|_2$.
Thus $\|f\|_{H^{m+2}}\le C(\|Lf\|_{H^m}+\|f\|_{H^m})$.
Induction and $L\ge1$ give one inequality; expanding $L^j$ gives
the other. Spectral truncation and smooth approximation identify
the domains as above. The argument also applies to $1+\mathscr L$
on the fixed tensor bundle, relating the spectral and chart norms.

Iterate the identity twice on the leftmost perturbed factor.
Reading from right to left, the three insertions in the remainder
take $H^6$ through $H^4,H^2$ to $L^2_g$. The intervening background
heat factors are contractions in the graph norms even at time zero,
and the final perturbed factor is bounded on $L^2_g$. The simplex
has volume $t^3/6$, so the remainder is bounded in $L^2_g$ by
$C_t|\varepsilon|^3\|h\|_\B^3\|f\|_{H^6}$.
Extracting the shifted coefficients and polarizing gives
\begin{align*}
 T_1[u]&=-\int_0^t T(t-s) A_u T(s)\dd s,\\
 T_2[u,v]&=\tfrac12\int_{0<s_2<s_1<t} T(t-s_1)
 \big[A_uT(s_1-s_2)A_v+A_vT(s_1-s_2)A_u\big]T(s_2)\dd s_2\dd s_1\\
 &\hspace{7mm}-\int_0^t T(t-s) B_{uv} T(s)\dd s .
\end{align*}
Removing the common shift multiplies these expressions by \(e^{bt}\). Both orderings and the direct quadratic insertion are present.

Fix $t>0$. Approximate each endpoint $\delta_X,\delta_a$ by smooth
functions in $H^{-2}$, allowing $X=a$. On the analytic side
$T_k(t/2)T_k(t/2)^\top:H^{-2}\to H^2$ is holomorphic and extends
$T_k(t)$, where $\top$ denotes bilinear transposition. Its derivatives
therefore admit the two endpoint limits. On the integral side
partition the simplex according to its longest interval. Move the
factors on its left to the left endpoint by transposition. Short
heat factors are bounded down to time zero on each dual space,
and an insertion maps $H^{-m}$ to $H^{-m-2}$ by the estimates above.
For the double insertion the pairs of indices presented to the
long interval, from left and right, are respectively
$(-2,-6),(-4,-4),(-6,-2)$. In all cases the long interval has
length $s\ge t/3$ and
\[
 \|T(s)\|_{H^{-6}\to H^6}
 \le C_g\sup_{\lambda\ge1}\lambda^6 e^{-t\lambda/3}<\infty .
\]
A single insertion uses $s\ge t/2$. These majorants at fixed $t$
are uniform over the simplex, including its corners, and multiply
the endpoint norms and the relevant direction norms. Dominated
convergence gives the asserted pairings, also for $H^6$ directions
by density. In Appendix~\ref{app:heat} integration by parts is first
performed at positive segment lengths; \eqref{eq:delta-action}
retains the differentiated contacts of the direct insertion.
The quadratic functional determines the slot-symmetric part by
\eqref{eq:polarization}. This proves the identification after
testing, not absolute convergence of each expanded kernel term.

\paragraph{The subtracted heat integral and the column.}
Put $S_k(t)=e^{bt}T_k(t)$, the unshifted transported semigroup,
and choose $\max I_*<c<\inf\operatorname{spec}H_0$.
Since $\|S_0(1)\|=e^{-\inf\operatorname{spec}H_0}<e^{-c}$,
continuity at time one gives $\|S_k(1)\|\le e^{-c}$ on a
smaller \emph{complex} ball. Splitting time into its integer
and fractional parts and using \eqref{eq:heat-sectorial-smoothing}
gives $\|S_k(t)\|_{2\to2}\le C e^{-ct}$. For $t\ge1$, sandwich
$S_k(t-1)$ between two half-time factors. Their evaluation rows
have bounded $L^2$ norms. Thus the transported column in $L^2_g$
and the natural diagonal in absolute value are bounded by
$C e^{-ct}$, also for the first two metric coefficients by Cauchy's
inequalities on a smaller ball. For $0<t\le1$ the corresponding
bounds are $Ct^{-1/2}$ for the column, by
\eqref{eq:heat-evaluation-scaled}--\eqref{eq:heat-sectorial-smoothing}
and transposition, and $Ct^{-1}$ for the diagonal. For derivatives
these bounds include the product of the direction norms.

For $E\in I_*$, $|w_E(t)|+|\partial_E w_E(t)|\le C_I t$ at
$0<t\le1$. The subtracted integrands and their first energy
derivatives are therefore bounded at zero, while for $t\ge1$
they are dominated by $C(1+t)e^{-(c-\max I_*)t}$.
The column integrand $e^{tE}S_k(t)\delta_a$ is integrable in
$L^2_g$ even without subtraction. Energy derivatives introduce
only powers of $t$. More generally the bounds persist in a smaller
complex energy neighborhood with $\sup\operatorname{Re}E<c$.
They justify differentiation of the complete integrals, by
Cauchy's formula and dominated convergence.

For real $k$ the spectral theorem gives the column integral
$f_{k,E}$, as is seen by testing against each eigenfunction.
On the diagonal use the nonnegative spectral series obtained by
Parseval on the half-time row, retaining the factor $\rho_k(a)^{-1}$.
With the same lower time cutoff at both energies, $w_E$ has fixed
sign for real $E$. Tonelli's theorem applied to $|w_E|$ and the
bounds above give precisely the convergent difference of spectral
multipliers in the subtracted-resolvent formula. Differentiation
now gives \eqref{eq:Phi-expansion} and the transported column
coefficients from the same heat responses. No unsubtracted diagonal
resolvent has been evaluated. The extra factor $t$ in
\eqref{eq:norm-semigroup} already ensures convergence there.

\paragraph{The segment cutoff in Appendix~\ref{app:heat}.}
There is a second order of integration in \eqref{eq:G-kernels-complete}.
First test the tensor slots and restrict every independent heat
segment to length at least $\eta>0$. At this cutoff smoothing and
exponential decay below the spectrum justify Fubini: on each of the
finitely many graph scales a positive segment absorbs any required
fixed power of $L$, with a constant depending on $\eta$.
The change from ordered times to segment lengths has unit Jacobian.
Each Laplace-transformed factor is therefore
\[
 \mathcal J_\eta(E)=e^{-\eta(H_0-E)}R_0(E)
\]
and converges strongly to $R_0(E)$ both
$H^{-2}\to L^2_g$ and $L^2_g\to H^2$, with uniform bounds, by
spectral calculus on the respective output spaces. Telescoping the
finite products in \eqref{eq:R-expansion}, starting at $\delta_a$
and alternating $L^2_g\to H^{-2}$ insertions with these inverses,
gives the same $G_1,G_2$ in $L^2_g$. The convergence also holds
after energy differentiation: the factors are uniformly bounded on
these scales on a complex neighborhood of
$I_*$, so one may use Cauchy's formula on a smaller disc.

If both endpoints coincide, first telescope the \emph{difference}
of each product at $E_R$ and $E$. Its one difference factor has
the stronger mapping $H^{-2}\to H^2$. Indeed
\[
 \partial_E \mathcal J_\eta(E)=e^{-\eta(H_0-E)}R_0(E)^2+\eta \mathcal J_\eta(E).
\]
The first term converges strongly on this scale. The second tends
strongly to zero: it is uniformly bounded by
$\eta\|e^{-\eta(H_0-E)}\|_{L^2\to H^2}\le C$ times the lower-scale
resolvent bound, and it vanishes in the limit on smooth data.
Integrate over the energy segment to obtain the difference claim.
To its right use the lower scale as above; to its left alternate
$H^2\to L^2_g$ insertions with $L^2_g\to H^2$ factors. The limit
can now be evaluated at $a$. This applies also to the lower-order
products multiplying the density corrections. It identifies both
cutoff procedures after testing and grouping the complete response.

\paragraph{Off-diagonal heat evaluation.}
For completeness the integral formed by testing at each total time
also converges locally uniformly for $X\ne a$. Take $\zeta$ smooth,
zero near $a$ and one near $K$. Conjugating $L_k$ by
$e^{\pm\lambda\zeta}$ adds first-order coefficients bounded by
$C_K\lambda$ and zeroth-order ones bounded by
$C_K(\lambda+\lambda^2)$ by the product rule.
On the contour for $t/2$ the spectral theorem gives
$\|\nabla\mathcal R(z)\|_{2\to2}\le C_\theta |z|^{-1/2}$
since $\|\nabla f\|_2\le\|L^{1/2}f\|_2$. For $\lambda=t^{-1/4}$
the extra perturbation times $\mathcal R(z)$ has norm at most
\[
 C_K\{\lambda |z|^{-1/2}+(\lambda+\lambda^2)|z|^{-1}\}
 =O_K(t^{1/4}),\qquad |z|\ge 2/t .
\]
Thus for small $t$ the same Neumann and contour estimates hold
for both conjugations, with a uniform inverse bound. For each
fixed $\lambda$ the multipliers preserve $H^2$, so the contour
operators are the conjugated semigroups. Their transposes exchange
the two signs. Pairing the two half-time rows at $X$ and $a$
bounds the weighted kernel by $C_K/t$; undoing the weight bounds
the transported kernel by $C_Kt^{-1}e^{-t^{-1/4}}$ on $K$.
Cauchy's inequalities give the same integrable majorant for its
first two metric coefficients on unit directions. The resulting
continuous integral agrees with the local resolvent representative
by the $L^2_g$ identity on compact neighborhoods away from $a$.
In particular, in \eqref{eq:G1-kernel} one may smooth the two
point sources in disjoint neighborhoods before integrating by
parts. The columns then converge in $L^2_g$, and in $H^2$ on
each smaller region away from their respective sources by the
two cutoffs above. A partition separating the sources permits
each pairing to pass to the limit, moving the insertion to the
regular column near either singularity. The product Laplacian
acts on its test coefficient, including all contacts.
This argument concerns the grouped heat
integral; it does not deduce pointwise convergence from the
segment-cutoff limit in $L^2_g$.

\paragraph{Scope of the estimates.}
After decreasing $r$ to lie inside the neighbourhoods
used above, $\|h\|_\B\leq\delta$ and
$|\varepsilon|<r/\delta$ for $\delta>0$ ensure
$\|\varepsilon h\|_\B<r$. This gives a common perturbation
interval on each bounded set of directions. The first and
second derivatives at the background metric define
continuous linear and bilinear maps on the whole of
$\B$, as required for the Gaussian contractions.


\begin{thebibliography}{99}
\raggedright
\bibitem{albeverio2005}
S. Albeverio, F. Gesztesy, R. H{\o}egh-Krohn, and H. Holden.

\emph{Solvable Models in Quantum Mechanics}. Second edition.
AMS Chelsea Publishing, Providence, RI, 2005.
\url{https://doi.org/10.1090/chel/350}.

\bibitem{erman2010}
F. Erman and O. T. Turgut.

Point interactions in two- and three-dimensional Riemannian manifolds.
\emph{Journal of Physics A: Mathematical and Theoretical} \textbf{43}(33), 335204 (2010).
\url{https://doi.org/10.1088/1751-8113/43/33/335204}.

\bibitem{dogan2012}
{\c{C}}. Do{\u{g}}an, F. Erman, and O. T. Turgut.

Existence of Hamiltonians for some singular interactions on manifolds.
\emph{Journal of Mathematical Physics} \textbf{53}(4), 043511 (2012).
\url{https://doi.org/10.1063/1.4705291}.

\bibitem{akbas2023}
K. G. Akba{\c{s}}, F. Erman, and O. T. Turgut.

On Schr{\"o}dinger operators modified by $\delta$ interactions.
\emph{Annals of Physics} \textbf{458}, 169468 (2023).
\url{https://doi.org/10.1016/j.aop.2023.169468}.

\bibitem{erman2025}
F. Erman and O. T. Turgut.

Completeness relation in renormalized quantum systems.
\emph{Frontiers in Physics} \textbf{13}, 1695365 (2025).
\url{https://doi.org/10.3389/fphy.2025.1695365}.

\bibitem{kato1995}
T. Kato.

\emph{Perturbation Theory for Linear Operators}. Second edition.
Classics in Mathematics.
Springer, Berlin, 1995.
\url{https://doi.org/10.1007/978-3-642-66282-9}.

\bibitem{davies1989}
E. B. Davies.

\emph{Heat Kernels and Spectral Theory}.
Cambridge Tracts in Mathematics, vol. 92.
Cambridge University Press, Cambridge, 1989.
\url{https://doi.org/10.1017/CBO9780511566158}.

\bibitem{chavel1984}
I. Chavel.

\emph{Eigenvalues in Riemannian Geometry}.
Pure and Applied Mathematics, vol. 115.
Academic Press, Orlando, 1984.
ISBN 9780121706401.
\url{https://shop.elsevier.com/books/eigenvalues-in-riemannian-geometry/chavel/978-0-12-170640-1}.

\bibitem{urakawa2017}
H. Urakawa.

\emph{Spectral Geometry of the Laplacian: Spectral Analysis and Differential Geometry of the Laplacian}.
World Scientific, 2017.
ISBN 9789813109100.
\url{https://books.google.com/books?id=XPAnDwAAQBAJ}.

\bibitem{borovitskiy2020}
V. Borovitskiy, A. Terenin, P. Mostowsky, and M. P. Deisenroth.

Mat{\'e}rn Gaussian processes on Riemannian manifolds.
In \emph{Advances in Neural Information Processing Systems}, vol. 33 (2020).
\url{https://proceedings.neurips.cc/paper/2020/hash/92bf5e6240737e0326ea59846a83e076-Abstract.html}.

\bibitem{robertnicoud2024}
D. Robert-Nicoud, A. Krause, and V. Borovitskiy.

Intrinsic Gaussian vector fields on manifolds.
In \emph{Proceedings of the 27th International Conference on Artificial Intelligence and Statistics}, vol. 238, pp. 1306--1314 (2024).
\url{https://proceedings.mlr.press/v238/robert-nicoud24a.html}.

\bibitem{clarke2015}
B. Clarke, D. Jakobson, N. Kamran, L. Silberman, and J. Taylor.

Gaussian measures on the of space of Riemannian metrics.
\emph{Annales math{\'e}matiques du Qu{\'e}bec} \textbf{39}, 129--145 (2015).
\url{https://doi.org/10.1007/s40316-015-0037-3}.

\bibitem{delloschiavo2024}
L. Dello Schiavo, E. Kopfer, and K.-T. Sturm.

A discovery tour in random Riemannian geometry.
\emph{Potential Analysis} \textbf{61}, 501--553 (2024).
\url{https://doi.org/10.1007/s11118-023-10118-0}.

\bibitem{bogachev1998}
V. I. Bogachev.

\emph{Gaussian Measures}.
Mathematical Surveys and Monographs, vol. 62.
American Mathematical Society, Providence, RI, 1998.
\url{https://doi.org/10.1090/surv/062}.

\bibitem{uhlenbeck1976}
K. Uhlenbeck.

Generic properties of eigenfunctions.
\emph{American Journal of Mathematics} \textbf{98}(4), 1059--1078 (1976).
\url{https://doi.org/10.2307/2374041}.

\bibitem{lenz2004}
D. Lenz, N. Peyerimhoff, and I. Veseli\'c.

Integrated density of states for random metrics on manifolds.
\emph{Proceedings of the London Mathematical Society}
\textbf{88}(3), 733--752 (2004).
\url{https://doi.org/10.1112/S0024611503014576}.

\bibitem{wangwymanxi2026}
X. Wang, E. L. Wyman, and Y. Xi.

Hearing the shape of a drum by knocking around.
\emph{Bulletin of the London Mathematical Society} \textbf{58}(1), e70255 (2026).
\url{https://doi.org/10.1112/blms.70255}.

\bibitem{hormander1968}
L. H\"ormander.

The spectral function of an elliptic operator.
\emph{Acta Mathematica} \textbf{121}, 193--218 (1968).
\url{https://doi.org/10.1007/BF02391913}.

\bibitem{baer2018}
C. B\"ar.

\emph{Spin Geometry}. Lecture notes, Universit\"at Potsdam, summer term 2011,
version of 20 March 2018, Theorem~3.3.1.
\href{https://www.math.uni-potsdam.de/fileadmin/user_upload/Prof-Geometrie/Dokumente/Lehre/Veranstaltungen/SS11/spingeo.pdf}{Universit\"at Potsdam lecture notes}.

\bibitem{janson1997}
S. Janson.

\emph{Gaussian Hilbert Spaces}. Cambridge Tracts in Mathematics, vol. 129.
Cambridge University Press, Cambridge, 1997.
\url{https://doi.org/10.1017/CBO9780511526169}.

\bibitem{langschwab2015}
A. Lang and C. Schwab.

Isotropic Gaussian random fields on the sphere: Regularity, fast simulation
and stochastic partial differential equations.
\emph{The Annals of Applied Probability} \textbf{25}(6), 3047--3094 (2015).
\url{https://doi.org/10.1214/14-AAP1067}.

\bibitem{rudnickueberschaer2012}
Z. Rudnick and H. Uebersch\"ar.

Statistics of wave functions for a point point interaction on the torus.
\emph{Communications in Mathematical Physics} \textbf{316}(3), 763--782 (2012).
\url{https://doi.org/10.1007/s00220-012-1556-2}.

\bibitem{ueberschaer2014}
H. Uebersch\"ar.

Quantum chaos for point point interactions on flat tori.
\emph{Philosophical Transactions of the Royal Society A:
Mathematical, Physical and Engineering Sciences}
\textbf{372}(2007), 20120509 (2014).
\url{https://doi.org/10.1098/rsta.2012.0509}.

\bibitem{berline2004}
N. Berline, E. Getzler, and M. Vergne.

\emph{Heat Kernels and Dirac Operators}.
Grundlehren Text Editions, Springer, Berlin, 2004,
Sec.~2.7.
\url{https://doi.org/10.1007/978-3-642-58088-8}.

\bibitem{saloffcoste1992}
L. Saloff-Coste.

Uniformly elliptic operators on Riemannian manifolds.
\emph{Journal of Differential Geometry} \textbf{36}(2), 417--450 (1992).
\url{https://doi.org/10.4310/jdg/1214448748}.

\bibitem{henry1981}
D. Henry.

\emph{Geometric Theory of Semilinear Parabolic Equations}.
Lecture Notes in Mathematics, vol.~840.
Springer, Berlin, 1981.
\url{https://doi.org/10.1007/BFb0089647}.

\end{thebibliography}
\end{document}